\documentclass {aastex701}

\usepackage{graphicx}
\usepackage{amsmath}
\usepackage{tikz}
\usetikzlibrary{decorations.pathreplacing}

\usepackage{xcolor}

\newif\ifshowrevision
\showrevisionfalse

\ifshowrevision
    \newcommand{\rev}[1]{%
        {\color{red}\ifmmode\else\bfseries\fi#1}%
    }
    \newenvironment{revision}
        {\begingroup\color{red}\bfseries}
        {\endgroup}
\else
    \newcommand{\rev}[1]{#1}
    
\fi

\begin{document}

\title{Wave Scattering across Sharp Stratification Transitions: I. Vertical Magnetic Fields}

\correspondingauthor{Cong Yu, Tao Cai}

\author{Yinglu Peng}
\email{pylurr@163.com}
\affiliation{
State Key Laboratory of Lunar and Planetary Sciences,
Macau University of Science and Technology,
Macau, China
}

\author{Bo-Qing Wu}
\email{bwubk@connect.ust.hk}
\affiliation{
School of Physics and Astronomy,
Sun Yat-Sen University,
Zhuhai 519082, China
}
\affiliation{
CSST Science Center for the Guangdong-Hong Kong-Macau Greater Bay Area,
Zhuhai 519082, China
}
\affiliation{
State Key Laboratory of Lunar and Planetary Sciences,
Macau University of Science and Technology,
Macau, China
}

\author{Qianyao Zhu}
\email{zhuqy36@mail2.sysu.edu.cn}
\affiliation{
School of Physics and Astronomy,
Sun Yat-Sen University,
Zhuhai 519082, China
}
\affiliation{
CSST Science Center for the Guangdong-Hong Kong-Macau Greater Bay Area,
Zhuhai 519082, China
}
\affiliation{
State Key Laboratory of Lunar and Planetary Sciences,
Macau University of Science and Technology,
Macau, China
}

\author{Cong Yu}
\altaffiliation{Co-corresponding author}
\email[show]{yucong@mail.sysu.edu.cn}
\affiliation{
School of Physics and Astronomy,
Sun Yat-Sen University,
Zhuhai 519082, China
}
\affiliation{
CSST Science Center for the Guangdong-Hong Kong-Macau Greater Bay Area,
Zhuhai 519082, China
}
\affiliation{
State Key Laboratory of Lunar and Planetary Sciences,
Macau University of Science and Technology,
Macau, China
}

\author{Tao Cai}
\altaffiliation{Co-corresponding author}
\email[show]{tcai@must.edu.mo}
\affiliation{
State Key Laboratory of Lunar and Planetary Sciences,
Macau University of Science and Technology,
Macau, China
}


\begin{abstract}
Internal waves provide a powerful probe of stellar interiors and internal magnetic fields, but magnetic mode conversion can substantially modify observable oscillation amplitudes. Previous studies of conversion between magnetogravity waves (MGWs) and slow magnetosonic (SM) waves have largely focused on smoothly varying stratifications. Here we investigate wave scattering across buoyancy-frequency transitions whose thickness is comparable to or smaller than the vertical wavelength using a local magneto-Boussinesq model with a uniform vertical magnetic field. We show that the scattering behavior is governed primarily by the ratio of transition width to incident vertical wavelength. In the one-sided evanescent regime, broad transitions favor nearly complete conversion into the opposite wave branch, whereas sharp transitions retain a larger same-branch reflected component. In the two-sided propagating regime, broader transitions favor same-branch transmission and suppress reflection, with the reflected fraction rapidly decreasing once the transition width exceeds the incident vertical wavelength. We further examine the sharp-interface limit, for which analytical solutions can be obtained. The resulting energy partition depends on the buoyancy-frequency contrast, wave frequency, and Alfvén speed. Near the turning frequency, mode conversion into the opposite reflected branch becomes particularly efficient. For mixed incident MGW--SM states, the energy partition depends not only on the incident wave composition but also strongly on the relative phase between the two incident components. These results identify the transition width relative to the vertical wavelength as a key parameter governing MGW--SM scattering and mode conversion. It may have implications for asteroseismic inference of internal magnetic fields.

\end{abstract}

\section{Introduction}\label{sec1}

\rev{Internal magnetic fields can strongly alter the propagation of gravity waves in stellar interiors \citep{Fuller_2015,Cantiello_2016,Lecoanet_2017}.} They may also transport angular momentum through radiative zones via magnetic stresses, potentially through mechanisms associated with the Tayler instability \citep{Fuller_2019}. \rev{However, magnetic fields in stellar interiors are difficult to observe directly. Asteroseismology provides a powerful means of probing stellar interiors through oscillation modes \citep{Bedding_2014}} \rev{and can constrain internal magnetic fields through their effects on these modes \citep{Fuller_2015,Cantiello_2016,Hatt_2024}.} Observations from \textit{Kepler} revealed strongly suppressed dipole-mode amplitudes in a subset of red giants \citep{Mosser_2012}. Subsequent studies demonstrated a pronounced dependence of the suppression on stellar mass and identified weaker suppression of quadrupole modes, while finding no evidence for octupole-mode suppression \citep{Stello_a_2016,Stello_b_2016}. Although nonlinear resonant mode coupling has been proposed as an alternative mechanism for reducing mixed-mode amplitudes \citep{Weinberg_2021}, the magnetic greenhouse effect introduced by \citet{Fuller_2015} attributes the suppression to gravity-wave energy leaking into a magnetized core, where it is trapped and prevented from efficiently returning to the stellar envelope. More recently, asteroseismic analyses have yielded quantitative constraints on the strengths of internal magnetic fields in red giant stars \rev{\citep{Li_2022,Deheuvels_2023,Li_2023,Hatt_2024,Deheuvels_2026,Villate_2026}}.

Magnetic tension modifies the dispersion relations and propagation properties of internal gravity waves (IGWs) and introduces additional magnetohydrodynamic wave branches. Numerical simulations have shown that sufficiently strong magnetic fields can efficiently reflect IGWs and alter their transmission through stellar interiors \citep{Rogers_2010,Rogers_2011}. Both theoretical and numerical investigations have further demonstrated that magnetic fields can trap wave energy in localized regions \citep{Fuller_2015,Loi_2018,Loi_2020}. In a magnetized, stably stratified medium, the gravity-wave-like branch becomes a magnetogravity wave (MGW), which can couple to a slow magnetosonic (SM) branch and thereby transfer energy between distinct wave modes. Using two-dimensional Cartesian models, \citet{Lecoanet_2017} showed that downward-propagating IGWs can undergo complete conversion into upward-propagating SM waves, both in a uniform magnetic field with a smoothly varying buoyancy frequency and in a spatially varying magnetic field with uniform stratification. Extending the latter configuration to nonaxisymmetric perturbations, \citet{David_2026} found that the coupled IGW--SM system interacts with an Alfv\'en continuum, producing mixed SM--Alfv\'en modes that undergo phase mixing and damping \rev{\citep[see also][]{Rui_2023}}. More recently, \citet{Rui_2026} examined arbitrarily shaped nonaxisymmetric magnetic fields in the presence of potentially rapid rotation and identified avoided crossings together with mode conversion between different magnetogravity-wave polarizations. Collectively, these studies demonstrate that magnetic-field geometry, dimensionality, and mode coupling can profoundly influence wave dynamics. In contrast, the effects of a rapidly varying stratification profile in the presence of an otherwise uniform vertical magnetic field remain comparatively unexplored.

Many theoretical descriptions of magnetic wave conversion rely on the scale separation assumed by the Wentzel--Kramers--Brillouin (WKB) approximation, whereby the background varies on a length scale much larger than the local wavelength \citep{Cally_2006,Gough_2007}. Within this framework, localized strong-field calculations have revealed wave reflection, trapping, and Alfv\'enic phase mixing \citep{Loi_2018}, while Hamiltonian ray-tracing analyses in spherical stellar models have identified reflected trajectories that remain predominantly gravity-like and trapped trajectories that acquire substantial Alfv\'enic character \citep{Loi_2020}. Building on these ideas, \citet{Muller_2025} quantified a continuous transition between negligible and complete magnetic mode suppression. \rev{The validity of WKB-based descriptions, however, becomes increasingly uncertain when the wavelength approaches the characteristic scale over which the magnetic field or stratification varies.} In the configuration considered here, the relevant comparison is between the vertical wavelength and the width of the buoyancy-frequency transition. When these scales are comparable, the assumption of a slowly varying background breaks down, and wave dynamics may be governed by nonlocal processes such as interface reflection and interbranch scattering that are not captured by standard local WKB theory.

Rapid or localized variations in the Brunt--V\"ais\"al\"a frequency are expected in a variety of stellar environments. \rev{In main-sequence stars with convective cores, the retreat of the convective core during stellar evolution leaves behind a chemical composition gradient near its outer boundary, producing a sharp feature in the buoyancy frequency that affects g-mode period spacings and mode trapping \citep{Miglio_2008}. In red giants, sharp structural variations in the buoyancy frequency, associated with local changes in chemical composition, can modify g-mode period spacings and mode inertias, with such effects occurring during certain evolutionary phases including early core-helium burning in red-clump stars \citep{Cunha_2015}. In hot B subdwarf stars, steep chemical gradients, particularly at the helium-to-hydrogen transition, produce variations in g-mode period spacings and affect mode trapping \citep{Charpinet_2013}.} Layered semiconvective regions introduce internal interfaces whose spacing can influence g-mode propagation when it becomes comparable to the vertical wavelength \citep{Belyaev_2015}. Wave transmission may also be enhanced by tunneling between adjacent propagating layers \citep{cai2021enhancement}. Similarly, near radiative--convective boundaries, wave transmission depends sensitively on both the shape and thickness of the buoyancy-frequency transition \citep{Cai_2021}. Resonant wave transmission can also substantially influence penetrative convection in rapidly rotating flows \citep{xu2024penetrative,sreenivasan2025penetrative}. Stellar-evolution calculations performed with Modules for Experiments in Stellar Astrophysics (MESA) predict steep composition gradients and convective boundaries, while diffusion and mixing prescriptions can modify these regions and produce localized structure in the buoyancy-frequency profile \citep{Paxton_2018}. Observationally, asteroseismic analyses and seismic modeling have provided evidence for structural discontinuities and buoyancy glitches within gravity-mode cavities. Such signatures have been linked to sharp variations in the Brunt--V\"ais\"al\"a frequency, chemical-composition gradients, and interfaces near the boundaries of g-mode propagation regions \citep{Vrard_2022,Guo_2026,Takata_2026}. These theoretical and observational considerations motivate an investigation of wave scattering in the presence of both a rapid stratification transition and an internal magnetic field.

In this work, we investigate linear scattering between magnetogravity-wave (MGW) and slow magnetosonic (SM) branches across a finite-width buoyancy-frequency transition in a local Cartesian magneto-Boussinesq model with a uniform vertical magnetic field. The buoyancy frequency is prescribed by a hyperbolic-tangent profile connecting two stably stratified regions, allowing us to examine both smooth and sharp transitions, including the discontinuous limit. Formulated in terms of dimensionless parameters describing the stratification contrast, wave frequency, magnetic-field strength, and transition width, the model applies to a broad range of local stellar conditions. We show that the scattering behavior naturally separates into two frequency regimes. In the one-sided evanescent regime, all incident energy is reflected, and the transition width controls its partition between MGW and SM channels, with sharp transitions retaining a larger same-branch reflected component than predicted by smooth-background conversion theory. In the two-sided propagating regime, finite-width solutions converge to the analytical sharp-interface limit as the transition becomes narrower, while coherent wave superpositions can significantly redistribute energy among reflected and transmitted channels.

\section{Linear magnetohydrodynamic waves in a uniform vertical magnetic field}\label{sec2}
\rev{We adopt a local Cartesian model centered on a region of rapid buoyancy-frequency variation. The vertical coordinate $z$ increases outward, while $(x,y)$ define the local horizontal plane. The reference density $\rho_0$, gravitational acceleration $g$, and background magnetic field $\boldsymbol{B}_0$ are taken to be uniform, while the background stratification is described by the vertically varying buoyancy frequency $N(z)$.}

\rev{The Boussinesq approximation assumes that the relevant vertical wave scales and the transition width are small compared with the background pressure and density scale heights. The wave frequency satisfies the acoustic scale-separation condition $\omega\ll c_s k$, where $c_s$ is the sound speed and $k$ is the total wavenumber. The magnetic field considered here satisfies $v_A\ll c_s$. Under these conditions, the perturbations are governed by the linearized magneto-Boussinesq equations \citep{Proctor_1982},}

\begin{align}
&\nabla \cdot \boldsymbol{v} = 0\,, \label{longitudinal}\\
&\rho_0\frac{\partial \boldsymbol{v}}{\partial t} = - \nabla p^{\prime} -\rho^{\prime} g\boldsymbol{e}_z + \frac{1}{4 \pi}\left(\nabla \times \boldsymbol{B}\right)\times \boldsymbol{B}_0\,, \label{consecutive_of_momentum}\\
&\frac{\partial \rho^{\prime}}{\partial t}=\frac{\rho_0 N^{2}}{g}v_z\,,\label{consecutive_of_energy}\\
&\frac{\partial \boldsymbol{B}}{\partial t}=\nabla \times\left(\boldsymbol{v}\times \boldsymbol{B}_0\right)\,. \label{magnet}
\end{align}
Here, $\boldsymbol{v}$, $p^{\prime}$, $\rho^{\prime}$, and $\boldsymbol{B}$ denote the Eulerian perturbations of the fluid velocity, pressure, density, and magnetic field, respectively. The parameter $\rho_0$ is the reference density, and $g$ denotes the magnitude of the gravitational acceleration, which is taken to be constant. 
The background density is decomposed as $\rho(z)=\rho_0+\tilde{\rho}(z)$, where $\tilde{\rho} \ll \rho_0$. The stratification is characterized by the vertical density variation $\tilde{\rho}(z)$, with the corresponding squared buoyancy frequency given by \citet{Astrophysical_flow}
\begin{equation}\label{N_sit} 
    N^{2}=-\frac{g}{\rho_0}\frac{d\tilde{\rho}}{dz}\,.
\end{equation}

We assume a uniform background magnetic field aligned with the vertical direction $\boldsymbol{B}_0=B_0\boldsymbol{e}_z$ throughout the transition layer. The associated Alfv\'en speed is $v_A=B_0/\sqrt{4\pi\rho_0}$, which is adopted as the magnetic control parameter throughout this work. For a uniform vertical field, $\nabla\cdot\boldsymbol B_0=0$ and $\nabla\times\boldsymbol B_0=0$. We neglect rotation and horizontal magnetic fields. Rotation alone modifies IGWs into gravito-inertial waves \citep{Cai_2021}, while the combined action of rotation and magnetic tension produces magneto-gravito-inertial waves, including magneto-Poincar\'{e} and magneto-Rossby branches \citep{Mathis_2011}. Here we focus exclusively on wave conversion between magnetogravity waves and slow magnetosonic waves in the presence of a vertical magnetic field.

The background state is steady and independent of the horizontal coordinates $(x,y)$. Following \citet{Astrophysical_flow}, perturbations are decomposed into horizontal Fourier normal modes,
$(p^{\prime},\rho^{\prime},\boldsymbol{v},\boldsymbol{B})\propto e^{i(\omega t-k_xx-k_yy)}$.
The governing equations can thus be reduced to a one-dimensional system in $z$ (see Appendix~\ref{equation} for the details) as
\begin{align}
&\frac{d \xi_z}{dz} = \frac{\Delta}{\omega}\,, \label{xi}\\
&\frac{d h^{\prime}}{dz} =  - (N^2 - \omega^2) \xi_z\,, \label{h'}\\
&\frac{d \Delta}{dz} =  \delta\,,\\
&\frac{d \delta}{dz} = \frac{k_{\perp}^2 \omega}{v_A^2} h' + \left(k_{\perp}^2-\frac{\omega^2}{v_A^2} \right) \Delta\,, \label{S}\\
&\frac{d^{2} \zeta}{dz^2} = -\zeta \frac{\omega^2}{v_A^2}\,, \label{T}
\end{align}
where $\xi_z$ is the vertical displacement perturbation and $i\omega\xi_z=v_z$, $h'=p'/\rho_0$ is the pressure perturbation per unit reference density, \rev{$\Delta=k_xv_x+k_yv_y$ and $\zeta=k_xv_y-k_yv_x$ are associated with the horizontal divergence and vertical vorticity, respectively, $\delta=d\Delta/dz$ is the vertical derivative of $\Delta$,} and $k_\perp^2=k_x^2+k_y^2$ is the squared horizontal wavenumber.
The wave branches are identified from the local dispersion relation. Assuming a plane-wave dependence, $ (\xi_z, h',\Delta,\delta) \propto e^{-i k_z z}$, the linearized equations yield 
\begin{equation} 
\label{dispersion} k^{2}\omega^{2}-N^{2}k_{\perp}^{2}-v_A^{2}k^{2}k_{z}^{2}=0\,, 
\end{equation} 
\rev{where $k^2=k_z^2+k_x^2+k_y^2$. Owing to horizontal isotropy, we orient the horizontal wavevector along the positive $x$ direction, so that $k_y=0$ and $k_x=k_\perp>0$. Solving Equation~(\ref{dispersion}) for $k_z$ yields two branches, corresponding to MGWs and SM waves, with vertical wavenumbers $k_{\rm MGW}$ and $k_{\rm SM}$:}
\begin{align} 
&k_{\rm MGW}^{2} = \frac{1}{2} \left( \frac{\omega^{2}}{v_A^{2}} -k_x^{2} -\sqrt{ \left(k_x^{2}+\frac{\omega^{2}}{v_A^{2}}\right)^2 -\frac{4N^2k_x^{2}}{v_A^{2}} } \right)\,, \label{k_IGW} \\
&k_{\rm SM}^{2} = \frac{1}{2} \left( \frac{\omega^{2}}{v_A^{2}} -k_x^{2} +\sqrt{ \left(k_x^{2}+\frac{\omega^{2}}{v_A^{2}}\right)^2 -\frac{4N^2k_x^{2}}{v_A^{2}} } \right)\,. \label{k_SM} 
\end{align}
\rev{In the short-vertical-wavelength limit $|k_z|\gg k_x$, Equation~(\ref{dispersion}) reduces to $\omega^2\simeq N^2k_x^2/k_z^2+v_A^2k_z^2$, consistent with the dispersion relation of \citet{Fuller_2015} in Cartesian geometry.}

\rev{For an MGW to propagate, $k_{\rm MGW}^{2}$ must be real and positive.} \rev{The condition $k_{\rm MGW}^{2}>0$ requires $\omega^{2}>k_x^{2}v_A^{2}$, while, for $k_{\rm MGW}^{2}$ to be real, the discriminant must be nonnegative.} We define the MGW--SM turning frequency as $\omega_{\rm c}^{2} \equiv 2Nk_xv_A-k_x^{2}v_A^{2}$, at which the discriminant vanishes and the two roots merge at
\begin{equation}\label{cr_kz}
k_{z,\rm c}^{2}=\frac{1}{2}\left(\frac{\omega_{\rm c}^{2}}{v_A^{2}}-k_x^{2}\right)=\frac{Nk_x}{v_A}-k_x^{2}\,.
\end{equation}
\rev{For $k_xv_A\ll N$, this frequency approaches $\omega_{\rm c}\simeq(2Nk_xv_A)^{1/2}$, the Cartesian counterpart of the magnetogravity frequency defined by \citet{Fuller_2015}.}
Throughout this paper we consider the regime $N>k_xv_A$, so that $\omega_{\rm c}^{2}>k_x^{2}v_A^{2}$. The turning frequency therefore provides the relevant lower bound for propagating MGW and SM solutions. Accordingly, the frequency range may be divided into two regimes: (i) $\omega_{\rm c}^{2}<\omega^{2}<N^{2}$, for which both MGW and SM branches propagate; and (ii) $\omega^2>N^2$, for which the MGW branch is evanescent while the SM branch, \rev{supported by magnetic tension}, remains propagating. For $\omega^{2}<\omega_{\rm c}^{2}$, neither branch corresponds to a propagating solution in this local analysis.

\begin{figure}[ht!]
    \centering 
    \includegraphics[width=0.5\linewidth]{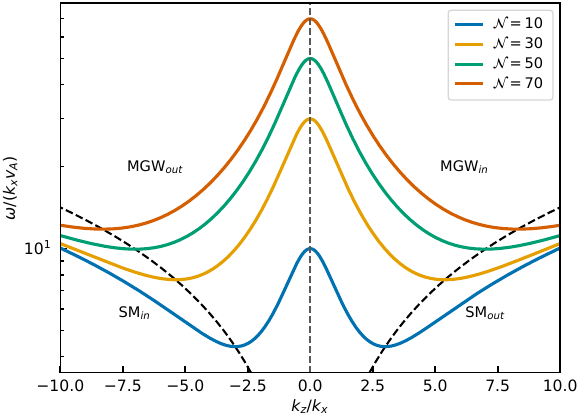}
    \caption{\rev{Dimensionless dispersion relations for different values of the normalized buoyancy frequency $\mathcal{N}=N/(k_xv_A)$, with $k_y=0$. The colored curves correspond to $\mathcal{N}=10$, $30$, $50$, and $70$.} The black dashed curves mark the MGW--SM turning locus, where the two roots for $k_z^2$ coincide. The gray vertical dashed line marks $k_z=0$. The annotations identify the incident and reflected MGW and SM branches.}
    \label{disper_figure}
\end{figure}

\rev{For $k_y=0$, normalizing the vertical wavenumber and frequency by $k_x$ and $k_xv_A$, respectively, reduces the dispersion relation to a form governed by a single parameter, $\mathcal{N}=N/(k_xv_A)$. Fig.~\ref{disper_figure} shows the dispersion relations of the MGW and SM branches for different values of $\mathcal{N}$.} The black dashed curves mark the MGW--SM turning locus, which separates the two branches of the dispersion relation. Since the vertical wavenumber $k_z$ can take either positive or negative values, the two signs correspond to opposite directions of vertical phase propagation. The MGW branch occupies the regime of smaller $|k_z|$, whereas the SM branch occurs at larger $|k_z|$. \rev{\citet{Lecoanet_2017} presented a similar figure using the approximation $k \approx |k_z|$, under which the positive- and negative-$k_z$ MGW branches remain disconnected at $k_z=0$. Here, we consider the full dispersion relation without this approximation. As $k_z\rightarrow0$, the full wavenumber $k=(k_x^{2}+k_z^{2})^{1/2}$ approaches $k_x$ rather than $|k_z|$, and the magnetic tension term in Equation~(\ref{dispersion}) vanishes. Consequently, $\omega\rightarrow N$, and the MGW branches with positive and negative $k_z$ connect at $k_z=0$.} The \rev{normalized} critical vertical wavenumber at the turning locus decreases as \rev{$\mathcal{N}$} decreases, indicating a progressive contraction of the parameter regime in which propagating MGWs can exist.
 
Several useful asymptotic limits can be obtained from Equations~(\ref{k_IGW}) and~(\ref{k_SM}). In the unstratified limit, $N\rightarrow0$, the vertical wavenumbers reduce to $k_{\rm MGW}^2 \rightarrow -k_x^2$ and $k_{\rm SM}^2 \rightarrow \omega^2 v_A^{-2}$. The MGW branch is therefore evanescent, whereas the SM branch remains propagating. At low frequencies, $\omega\ll N$, and when magnetic effects
on the MGW wavenumber are small, $k_xv_A N/\omega^2\ll1$,
the two vertical wavenumbers are approximately
\begin{equation}\label{k_IGW_z}
k_{\rm MGW}^{2}\simeq k_x^{2}\frac{N^{2}}{\omega^{2}}\,,
\qquad
k_{\rm SM}^{2}\simeq\frac{\omega^{2}}{v_A^{2}}\,.
\end{equation}
These expressions recover the low-frequency asymptotic forms
derived by \citet{Lecoanet_2017}.

We quantify mode conversion using the time-averaged wave-energy flux. \rev{The corresponding wave-energy conservation law and flux expression are derived in Appendix~\ref{app:energy_flux}.} Energy conservation implies that the wave-energy flux is
\begin{equation} \label{wave_flux} 
\boldsymbol{S}_{\rm flux} = p^{\prime}\boldsymbol{v} +\frac{1}{4\pi}\boldsymbol{B}\times \left(\boldsymbol{v}\times\boldsymbol{B}_0\right)\,, \end{equation} 
and its time-averaged vertical component is 
\begin{equation} \label{energy} 
\overline{\left(\frac{\boldsymbol{S}_{\rm flux}}{\rho_0}\right)}_{z} = \frac{1}{2} \operatorname{Re} \left[ i\omega \left( h^{\prime *}\xi_z + \frac{v_A^{2}}{k_x^{2}\omega^2}\Delta^{*}\delta \right) \right]\,, 
\end{equation} 
where the overbar denotes an average over one wave period and \rev{asterisks denote} complex conjugation.

\rev{\citet{Lecoanet_2017} considered two configurations with varying background profiles. In one configuration, $B$ is held constant while $N$ varies, whereas in the other, $N$ is held constant while $B$ varies. Motivated by their study, we focus here on the former configuration, with a spatially varying $N$ and a constant $B$. This setup allows us to isolate the effects of stratification transitions on wave scattering. Unlike \citet{Lecoanet_2017}, who adopted a linearly varying profile for $N$, we model the transition using a hyperbolic-tangent buoyancy-frequency profile. This choice provides a smoother representation of the stratification transition region. Furthermore, whereas their study considered a relatively broad transition layer, we treat the layer width as a free parameter. This enables us to investigate both sharp and gradual stratification transitions within a unified framework. In particular, we model the stratification transition using a profile}
\begin{equation} \label{N} 
N(z)= \left(\frac{N_1-N_2}{2}\right) \tanh\left(\frac{z}{H}\right) +\frac{N_1+N_2}{2}\,, 
\end{equation} 
\rev{where $N_1$ and $N_2$ are the asymptotic buoyancy frequencies in the incident/reflected and transmitted regions, respectively. The transition is centered at $z=0$ and has a characteristic scale $H$. We define the nominal transition region as $-2H\leq z\leq 2H$, corresponding to a width $d=4H$. Across this interval, the buoyancy frequency $N$ undergoes a fraction $\tanh(2)\simeq0.964$ of its total change between the two asymptotic values.} Using $N_2$ and $k_x^{-1}$ as the characteristic frequency and length scales, the scattering problem is specified by 
\begin{equation} \label{dimensionless_parameters} \eta_N=\frac{N_1}{N_2}\,,\qquad \widehat{\omega}=\frac{\omega}{N_2}\,,\qquad \mathcal{A}=\frac{k_xv_A}{N_2}\,,\qquad \widehat{H}=k_xH\,. \end{equation} 
For each propagating branch $j\in\{\mathrm{MGW},\mathrm{SM}\}$, we define the vertical wavelength \begin{equation}
\lambda_{z,j}=\frac{2\pi}{|k_{z,j}|}, 
\end{equation} and the normalized transition width \begin{equation}
\label{normalized_transition_width} \frac{d}{\lambda_{z,j}} = \frac{2H|k_{z,j}|}{\pi}\,, 
\end{equation}
\rev{which measures the width of the transition relative to the vertical wavelength and is related to the dimensionless wavenumber by $|k_{z,j}|d=2\pi d/\lambda_{z,j}$.} 

\rev{
We now discuss the applicability of the local model to global stellar structure. Here, the term local model refers to the plane-parallel Cartesian approximation, in which stellar curvature is neglected and the background quantities vary only in the vertical direction. In the vicinity of a stellar radius $r_0$, the vertical direction of the Cartesian model corresponds to the stellar radial direction.
For a spherically symmetric configuration that preserves the spherical-harmonic angular structure of degree \(\ell\), such as the idealized monopolar magnetic-field configuration discussed by \citet{Rui_2023}, the Cartesian horizontal wavenumber can be approximately identified with its spherical counterpart,
\begin{equation}
k_x \rightarrow k_h \simeq \frac{\sqrt{\ell(\ell+1)}}{r_0}\,.
\end{equation}
This identification relates the horizontal length scale of the local Cartesian model to that of a spherical mode, while neglecting global curvature effects and the global determination of stellar eigenfunctions and eigenfrequencies. It should be regarded as an approximate correspondence rather than a general description of the horizontal structure in more realistic magnetic-field geometries. With this identification, the dimensionless parameters in Equation~(\ref{dimensionless_parameters}) become
\begin{equation}
\mathcal{A}=\frac{\sqrt{\ell(\ell+1)}\,B_0}{r_0 N_2\sqrt{4\pi\rho_0}}\,,
\qquad
\widehat{H}=\frac{\sqrt{\ell(\ell+1)}\,H}{r_0}\,.
\end{equation}
For more general magnetic-field configurations, the horizontal eigenfunctions need not retain the form of ordinary spherical harmonics, and the relation $k_h=\sqrt{\ell(\ell+1)}/r$ is no longer generally applicable. The wave structure must instead be determined from the corresponding magnetohydrodynamic wave equations \citep{Rui_2023,rui2024asteroseismic,Rui_2026}. Our local Cartesian model treats $k_x$ as an independent parameter, without assuming a particular global horizontal eigenfunction.
Importantly, the local Cartesian approximation should be distinguished from the radial WKB approximation employed in many previous studies \citep{Lecoanet_2017,Lecoanet_2022,Rui_2023,rui2024asteroseismic,Rui_2026,David_2026}. In our model, the vertical wave structure is obtained by directly solving the governing equations without invoking a WKB approximation in the vertical direction. This allows us to investigate wave reflection and mode conversion across sharp gradients in the buoyancy frequency, where the radial WKB approximation may break down. Our results may therefore provide qualitative insight into wave propagation and mode conversion in more general stellar magnetic-field configurations, even when their horizontal wave structures differ from ordinary spherical harmonics.
}

\rev{Under this spherical-harmonic description,} a local stellar application is therefore specified by $\ell$, $r_0$, $\rho_0$, $N_1$, $N_2$, $B_0$, $\omega$, and $H$, evaluated in the vicinity of the transition layer. \rev{For more general magnetic field geometries, a local short-wavelength description is also possible when both radial and horizontal wavelengths are small compared with the corresponding large-scale background variation scales, with $k_h$ treated as a local horizontal wavenumber.} The local approximation further requires the characteristic length scales of the problem to remain small compared with the relevant \rev{large-scale stellar background scales}, such as the pressure scale height $H_P$ \rev{and the density scale height. The buoyancy-frequency transition scale $H$, however, may be comparable to or smaller than the vertical wavelength. The Boussinesq approximation filters out acoustic waves and requires $\omega\ll c_sk$, where $c_s$ is the sound speed. For the propagating SM branch at $\omega>N$, Equation~(\ref{dispersion}) gives $\omega/k<v_A$, so this condition is satisfied when $v_A\ll c_s$. For the MGW branch, however, $k_z$ approaches zero as $\omega$ approaches $N$, and the acoustic frequency scale approaches $c_sk_x$, corresponding to the local Lamb frequency in a stellar application. Compressibility may therefore become important near the upper frequency limit of the MGW branch in stellar regions where the buoyancy and Lamb frequencies are comparable.}

We further show that the local model is consistent with previous studies of magnetized red-giant interiors in the low-frequency limit, $\omega \ll N$. In this limit, the weak-field root of the MGW--SM turning condition yields the critical magnetic field
\begin{equation}
B_{\rm c}
\simeq
\frac{\sqrt{4\pi\rho_0}}{2k_h}
\frac{\omega^2}{N}\,.
\end{equation}
For dipole modes, $k_h=\sqrt{2}/r_0$, and hence
\begin{equation}
\frac{B_{\rm c}}{\sqrt{4\pi\rho_0}}
\simeq
\frac{1}{\sqrt{8}}
\frac{\omega^2 r_0}{N}\,,
\end{equation}
which recovers the critical-field scaling obtained in previous studies of magnetized red-giant interiors \citep{Fuller_2015,Lecoanet_2017}. 

\rev{The WKB approximation is commonly employed in wave analysis and requires the local wavenumber to vary slowly over an oscillation scale. In the present problem, $H$ characterizes the length scale over which the background buoyancy frequency varies.} Using the weak-field, low-frequency estimate in Equation~(\ref{k_IGW_z}), the vertical wavenumber of the MGW is given by
\begin{equation}
|k_{z,\mathrm{MGW}}|\simeq\frac{k_hN}{\omega}\,.
\end{equation}
\rev{Accordingly, the product of the vertical wavenumber and the characteristic transition scale is}
\begin{equation}
\rev{|k_{z,\mathrm{MGW}}|H\simeq\frac{k_hHN}{\omega}\,,}
\end{equation}
\rev{and away from turning points, the WKB condition for a substantial variation in stratification over the scale $H$ can be estimated as}
\begin{equation}
\rev{\frac{k_hHN}{\omega}\gg1\,.}
\end{equation}
For example, for $\omega/N\sim10^{-2}$, \rev{a typical value in red giant cores}, this condition becomes
\begin{equation}
\rev{k_hH\gg10^{-2}\,.}
\end{equation}
Thus, the WKB approximation is expected to be well satisfied in the low-frequency regime when the horizontal wavenumber is sufficiently large and the transition zone is sufficiently broad. However, it may become invalid when the transition is sharp, especially for waves with small horizontal wavenumbers. In this paper, we investigate wave transmission across both finite-width and sharp transition regions, thereby covering both the WKB and non-WKB regimes. \rev{These findings may also provide qualitative insight into wave propagation across sharp stratification transitions in more general magnetic field geometries where the radial WKB approximation breaks down.}

\section{Wave scattering across finite-width transitions}
\label{sec3}

\begin{figure}[ht!]
\centering
\begin{minipage}[t]{0.45\linewidth}
    \vspace{0pt}
    \centering
    \begin{tikzpicture}
        \node[anchor=south west,inner sep=0] (geom) at (0,0) {\resizebox{\linewidth}{!}{%
            \begin{tikzpicture}[scale=0.95, every node/.style={scale=0.95,anchor=center,inner sep=2pt},font=\fontsize{9}{10}\selectfont,line width=0.9pt]
                \filldraw[draw=cyan!20,fill=cyan!20,domain=0:2.5] plot(\x,{3-2.8*tanh(2*\x-6)})--(2.5,0)--(0,0)--cycle;
                \filldraw[draw=magenta!20,fill=magenta!20,domain=2.5:3.5] plot(\x,{3-2.8*tanh(2*\x-6)})--(3.5,0)--(2.5,0)--cycle;
                \filldraw[draw=yellow!20,fill=yellow!20,domain=3.5:6] plot(\x,{3-2.8*tanh(2*\x-6)})--(6,0)--(3.5,0)--cycle;

                \draw[-latex] (-0.2,0)--(6.3,0) node[right] {$z$};
                \draw[-latex] (0,-0.2)--(0,6.3) node[above] {$N$};
                \foreach \x/\xtext in {0/-4,1.5/-2,3/0,4.5/2,6/4}
                    \draw (\x cm,1pt)--(\x cm,-1pt) node[anchor=north] {$\xtext$};
                \draw[very thick,domain=0:6] plot(\x,{3-2.8*tanh(2*\x-6)});
                \draw[dashed] (2.5,4.9)--(2.5,0);
                \draw[dashed] (3.5,0.9)--(3.5,0);

                \draw[red,<-,domain=3:5] plot(\x,{0.25*\x+9/4+0.1*sin(100*pi*\x)}) node[right,black] {incident wave (MGW)};
                \draw[red,->,domain=3:5] plot(\x,{-0.25*\x+15/4+0.1*sin(100*pi*\x)}) node[right,black] {reflected wave (MGW)};
                \draw[blue,<-,domain=3:3.5] plot(\x,{2*\x-3+0.2*sin(800*pi*\x)}) node[right,black] {incident wave (SM)};
                \draw[blue,->,domain=3:3.5] plot(\x,{-2*\x+9+0.2*sin(800*pi*\x)}) node[right,black] {reflected wave (SM)};
                \draw[violet,domain=2.5:3] plot(\x,{\x+0.5*sin(800*pi*\x)*(exp(3*\x)/exp(9))^2});
                \node[align=center] at (1.25,2.35) {decaying\\MGW--SM\\mode};

                \node at (1,6) {$N_2$};
                \node at (5,0.4) {$N_1$};
                \node at (3,-1.0) {(transition width)};
                \draw[decorate,decoration={brace,amplitude=0.3cm},orange,yshift=-0.2cm] (3.5,0)--(2.5,0) node[midway,yshift=-0.5cm,black] {$d=4H$};
            \end{tikzpicture}%
        }};

        \begin{scope}[x={(geom.south east)},y={(geom.north west)}]
            \node[anchor=north west,font=\fontsize{9}{10}\selectfont\bfseries,inner sep=1pt] at (-0.05,1.05) {(a)};
        \end{scope}
    \end{tikzpicture}
\end{minipage}\hfill
\begin{minipage}[t]{0.48\linewidth}
    \vspace{0pt}
    \centering
    \begin{tikzpicture}
        \node[anchor=south west,inner sep=0] (wave) at (0,0) {\includegraphics[width=\linewidth]{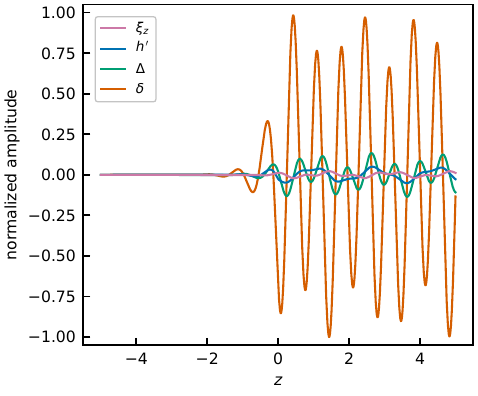}};

        \begin{scope}[x={(wave.south east)},y={(wave.north west)}]
            \node[anchor=north west,font=\fontsize{9}{10}\selectfont\bfseries,fill=white,inner sep=1pt] at (0.06,1.05) {(b)};
        \end{scope}
    \end{tikzpicture}
\end{minipage}
\caption{
Scattering geometry and a representative wave field in the one-sided evanescent regime.
(a) Schematic of the buoyancy-frequency transition centered at
$z=0$, with nominal width $d=4H$, connecting $N_2$ on the
transmitted side and $N_1$ on the incident side. The black curve
shows $N(z)$, the vertical dashed lines mark the nominal transition
region, and the arrows indicate the incident and reflected MGW and
SM components. The purple curve represents a spatially decaying
transmitted MGW--SM mode.
(b) Spatial profiles of $\xi_z$, $h'$, $\Delta$, and $\delta$ for pure MGW incidence at $\omega=1.0$ and $H=0.025$, with all remaining parameters fixed at their fiducial values. The perturbation variables are shown with a common normalization.
}
\label{fig:scattering_geometry}
\end{figure}

In this section, we investigate how the width of the buoyancy-frequency transition influences wave reflection, transmission, and mode conversion between magnetogravity waves (MGWs) and slow magnetosonic (SM) waves. We consider two stably stratified regions connected by a hyperbolic-tangent buoyancy-frequency profile, as defined in Eq.~(\ref{N}), and threaded by a uniform vertical magnetic field. The configuration is illustrated in Figure~\ref{fig:scattering_geometry}(a). Waves are incident from the upper region, where $z>0$ and $N=N_1$, with reflected waves propagating back into this region and transmitted waves entering the lower region, where $z<0$ and $N=N_2$. The transition is centered at $z=0$ and has a nominal width of $d=4H$.

\rev{The system is characterized by four independent dimensionless parameters: $\eta_N$, $\widehat{\omega}$, $\mathcal{A}$, and $\widehat{H}$, as mentioned in Equation~(\ref{dimensionless_parameters}). For convenience, we specify the parameters $N_1$, $N_2$, $\omega$, $k_x$, $v_A$, and $H$ in our numerical calculations, although the solutions depend only on their four dimensionless combinations. Unless otherwise stated, we adopt $N_1=3.5$, $N_2=6.5$, $k_x=1$, and $v_A=0.1$ in code units throughout this study, while the wave frequency $\omega$ and transition-layer scale $H$ are varied to investigate their effects on wave propagation and mode conversion. These choices correspond to a fixed buoyancy-frequency ratio $\eta_N=N_1/N_2$ and magnetic parameter $\mathcal{A}=k_xv_A/N_2$ (corresponding to $\eta_N\simeq0.5385$ and $\mathcal{A}\simeq0.0154$), with $\widehat{\omega}$ and $\widehat{H}$ serving as the primary control parameters in our parameter study. By varying the wave frequency, we examine both the one-sided evanescent and two-sided propagating regimes under the same stratification and magnetic field conditions.} The turning-frequency condition $\omega_{\rm c}(N)=\sqrt{2Nk_xv_A-k_x^2v_A^2}$ then gives $\omega_{\rm c,1}=0.8307$ and $\omega_{\rm c,2}=1.1358$ for $N=N_1$ and $N=N_2$, respectively. These frequencies define the one-sided evanescent regime, $\omega_{\rm c,1}<\omega<\omega_{\rm c,2}$, in which both MGW and SM modes propagate in the incident region while the transmitted-side solutions are evanescent, and the two-sided propagating regime, $\omega_{\rm c,2}<\omega<N_1$, in which both branches propagate on either side of the transition.

At each frequency, we construct two linearly independent solutions for the state vector $\boldsymbol q=(\xi_z,h',\Delta,\delta)^{\rm T}$ from the eigenmodes in the transmitted region. In the one-sided evanescent regime, we select the two modes that decay as $z\rightarrow-\infty$; in the two-sided propagating regime, we select the two modes that carry energy into the transmitted region. These solutions are then integrated toward the incident region and decomposed into incident and reflected MGW and SM components. The computational boundaries are placed sufficiently far from the transition that $N(z)$ reaches its asymptotic values. Each modal energy-flux fraction is normalized by the total incident
energy flux. For example,
\begin{equation}
I_{\rm MGW,out}
=
\frac{|S_{\rm MGW,out}|}{|S_{\rm in}|}\,,
\qquad
|S_{\rm in}|
=
|S_{\rm MGW,in}|+|S_{\rm SM,in}|\,.
\end{equation}
The other energy-flux fractions are defined analogously. The
subscripts `in', `out', and `t' denote incident, reflected, and
transmitted waves, respectively.

To illustrate the resulting wave field, we consider pure MGW incidence at $\omega=1.0$ and $H=0.025$ at the fiducial parameter values. In the transmitted region, the two decaying solutions are linearly combined such that the incident-SM amplitude vanishes. Figure~\ref{fig:scattering_geometry}(b) shows the resulting wave field. The wave field oscillates in the incident region and decays exponentially in the transmitted region. On the incident side, it is a superposition of the incident MGW and the reflected MGW and SM components. Because the transmitted region supports no propagating wave, the total incident energy flux is fully reflected and redistributed between the reflected MGW and SM branches. The modal superposition also modifies the phase relations among the wave variables; for example, $\xi_z$ and $\Delta$ do not exhibit the $\pi/2$ phase difference characteristic of a pure mode. The normalized energy-flux fractions are $I_{\rm MGW,in}=1$, $I_{\rm SM,in}\simeq0$, $I_{\rm MGW,out}\simeq0.180$, and $I_{\rm SM,out}\simeq0.820$. Thus, the pure incident MGW is predominantly converted into the reflected SM branch, illustrating strong redistribution of energy between the MGW and SM branches upon reflection.

\subsection{Wave scattering in the one-sided evanescent regime}
\label{sec:one_sided_evanescent}
\begin{figure}[p]
\centering
\begin{minipage}{0.75\linewidth}
\centering

\begin{tikzpicture}
    \node[anchor=south west,inner sep=0] (fiducialmgw) at (0,0) {\includegraphics[width=\linewidth]{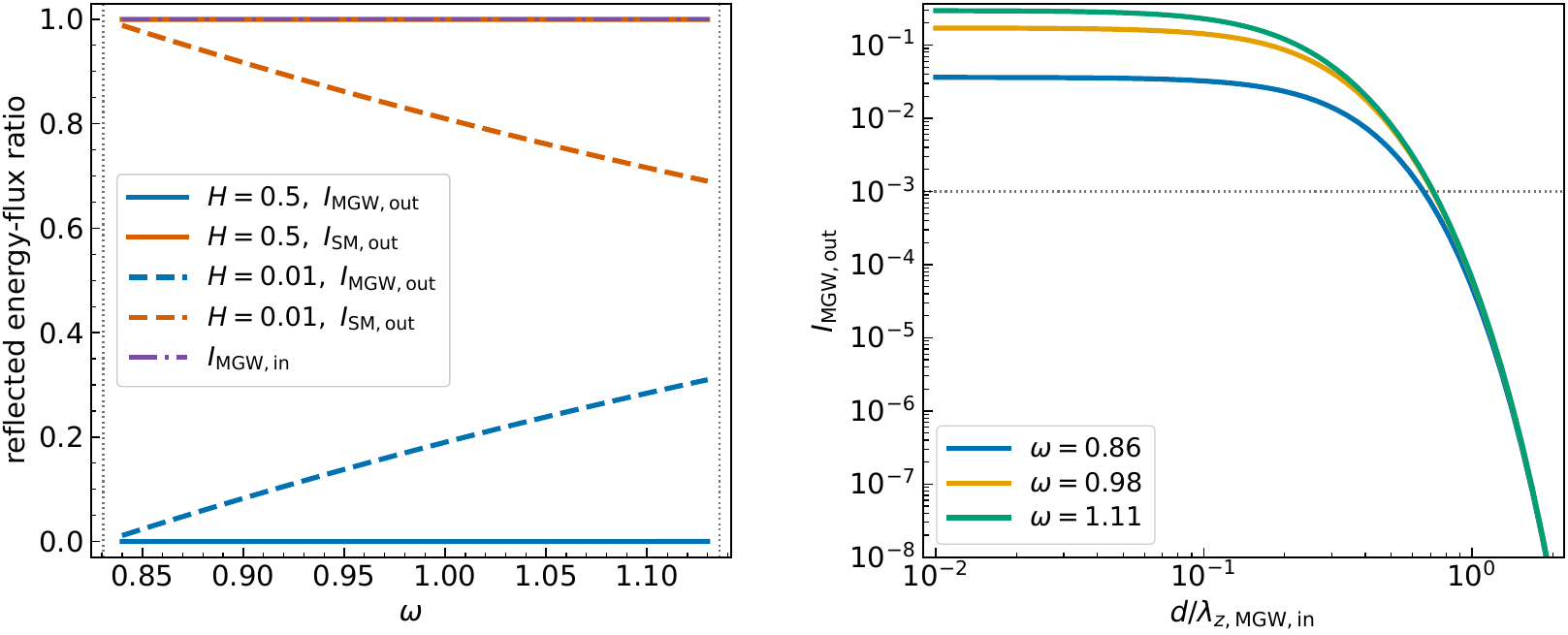}};
    \begin{scope}[x={(fiducialmgw.south east)},y={(fiducialmgw.north west)}]
        \node[anchor=south west,font=\fontsize{10}{11}\selectfont\bfseries,inner sep=0pt,yshift=3pt] at (0.0,1) {(a)\quad\textnormal{Incident MGW (fiducial)}};
        \node[anchor=south west,font=\fontsize{10}{11}\selectfont\bfseries,inner sep=0pt,yshift=3pt] at (0.52,1) {(b)};
    \end{scope}
\end{tikzpicture}

\par\vspace{3pt}

\begin{tikzpicture}
    \node[anchor=south west,inner sep=0] (fiducialsm) at (0,0) {\includegraphics[width=\linewidth]{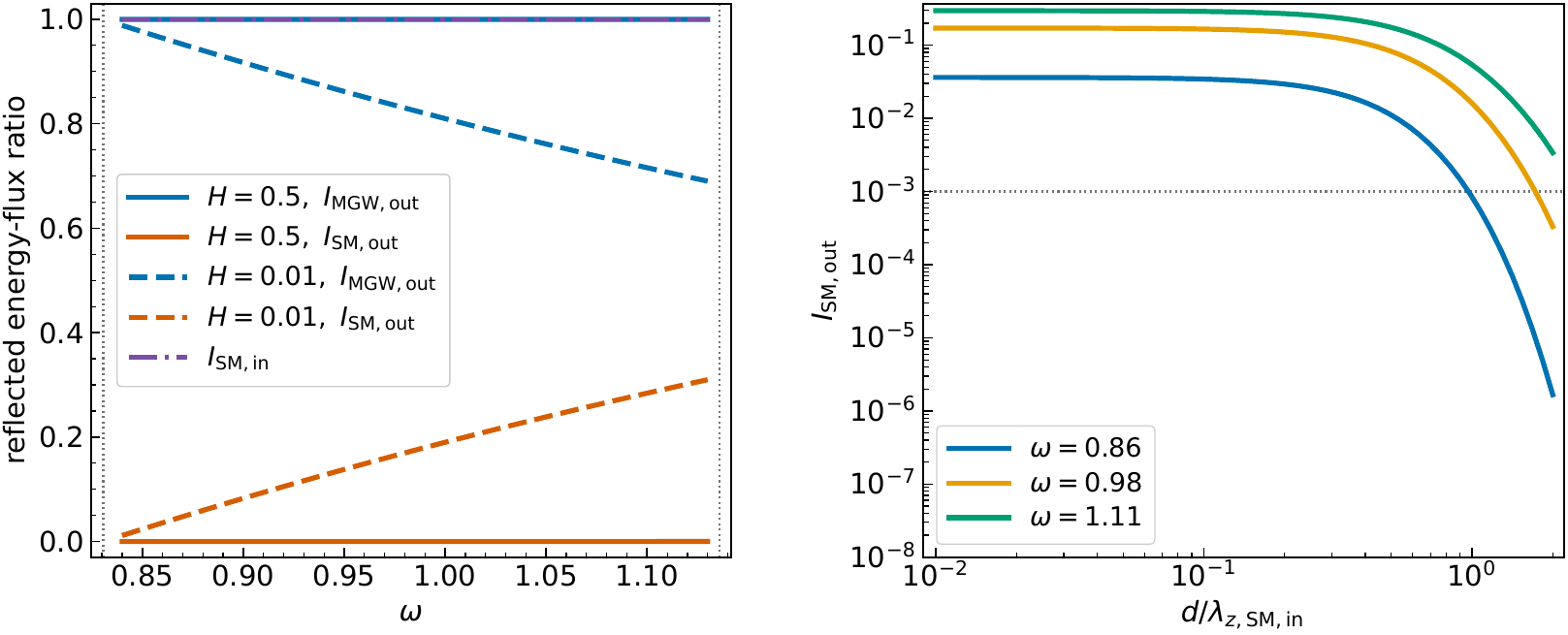}};
    \begin{scope}[x={(fiducialsm.south east)},y={(fiducialsm.north west)}]
        \node[anchor=south west,font=\fontsize{10}{11}\selectfont\bfseries,inner sep=0pt,yshift=3pt] at (0.0,1) {(c)\quad\textnormal{Incident SM (fiducial)}};
        \node[anchor=south west,font=\fontsize{10}{11}\selectfont\bfseries,inner sep=0pt,yshift=3pt] at (0.52,1) {(d)};
    \end{scope}
\end{tikzpicture}

\par\vspace{3pt}

\begin{tikzpicture}
    \node[anchor=south west,inner sep=0] (lowfrequencymgw) at (0,0) {\includegraphics[width=\linewidth]{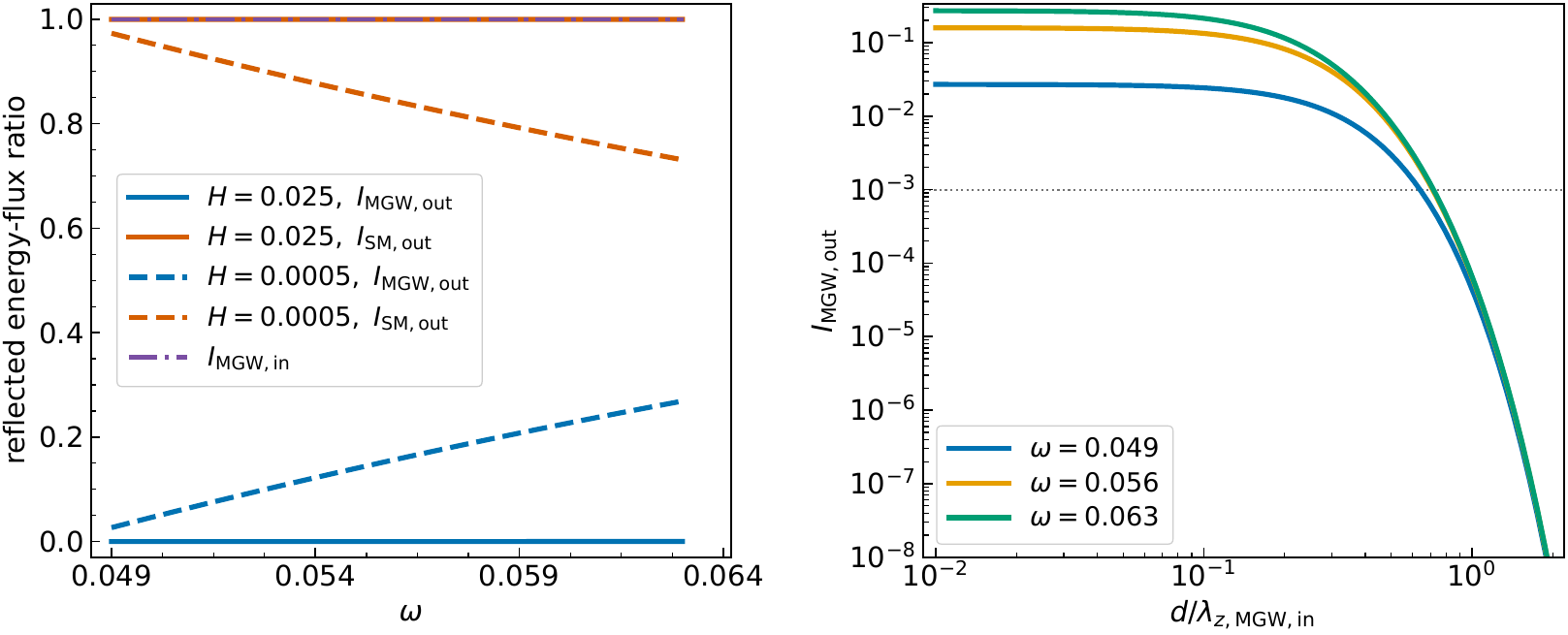}};
    \begin{scope}[x={(lowfrequencymgw.south east)},y={(lowfrequencymgw.north west)}]
        \node[anchor=south west,font=\fontsize{10}{11}\selectfont\bfseries,inner sep=0pt,yshift=3pt] at (0.0,1) {(e)\quad\textnormal{Incident MGW (low frequency)}};
        \node[anchor=south west,font=\fontsize{10}{11}\selectfont\bfseries,inner sep=0pt,yshift=3pt] at (0.52,1) {(f)};
    \end{scope}
\end{tikzpicture}

\end{minipage}
\caption{Reflected energy-flux fractions in the one-sided evanescent regime. \rev{Panels (a,b) show pure MGW incidence at the fiducial parameter values, panels (c,d) show pure SM incidence at the same fiducial parameter values, and panels (e,f) show pure MGW incidence at much lower relative frequencies with $v_A=3.25\times10^{-4}$.} Panels (a,c,e) show the reflected MGW and SM energy-flux fractions versus $\omega$. Panel (b) shows the same-branch reflected-MGW fraction $I_{\rm MGW,out}$ versus $d/\lambda_{z,\mathrm{MGW,in}}$, panel (d) shows the same-branch reflected-SM fraction $I_{\rm SM,out}$ versus $d/\lambda_{z,\mathrm{SM,in}}$, and panel (f) shows $I_{\rm MGW,out}$ versus $d/\lambda_{z,\mathrm{MGW,in}}$ in the low-frequency regime. Solid and dashed curves correspond to $H=0.5$ and $H=0.01$ in panels (a,c), and to $H=0.025$ and $H=5\times10^{-4}$ in panel (e), respectively. Curves in panels (b,d,f) correspond to the fixed frequencies indicated in the legends. The vertical reference lines in panels (a,c) mark $\omega_{\rm c,1}$ and $\omega_{\rm c,2}$, and the horizontal reference lines in panels (b,d,f) mark $10^{-3}$. Values below $10^{-8}$ lie outside the displayed ranges in panels (b,d,f). All energy-flux fractions are normalized by the corresponding prescribed incident flux.}
\label{fig:one_sided_width_comparison}
\end{figure}

In the one-sided evanescent regime, we prescribe either a pure MGW or a pure SM incident wave and examine how the transition width partitions the fully reflected energy between the MGW and SM branches. Propagating MGW and SM modes exist in the incident region ($z>0$), whereas the transmitted region ($z<0$) supports only evanescent solutions. The two decaying transmitted-side basis solutions are linearly combined to impose either pure MGW incidence, $(A_{\rm MGW,in},A_{\rm SM,in})=(1,0)$, or pure SM incidence, $(A_{\rm MGW,in},A_{\rm SM,in})=(0,1)$, where $A_{\rm MGW,in}$ and $A_{\rm SM,in}$ denote the incident modal amplitudes. Because the transmitted disturbance decays as $z\rightarrow-\infty$, the transmitted far field carries no net time-averaged energy flux. Conservation of energy therefore requires, for either prescribed incident state,
\begin{equation}
I_{\rm MGW,out}+I_{\rm SM,out}=1\,.
\end{equation}
For the fiducial pure-MGW case shown in Figure~\ref{fig:one_sided_width_comparison}(a,b), increasing the transition width transfers reflected energy from the MGW branch to the SM branch. In Figure~\ref{fig:one_sided_width_comparison}(a), at the representative frequency $\omega=1.0$, the two widths $H=0.5$ and $H=0.01$ correspond to $d/\lambda_{z,\mathrm{MGW,in}}\simeq1.15$ and $0.023$, representing wavelength-scale and sharp transitions, respectively. Nearly all of the incident energy returns through the reflected SM branch for $H=0.5$, whereas the reflected-MGW fraction is appreciable and increases with $\omega$ over the sampled frequency range for $H=0.01$.
In Figure~\ref{fig:one_sided_width_comparison}(b), three representative frequencies, $\omega=0.86$, $0.98$, and $1.11$, are selected directly from the lower, intermediate, and upper parts of the one-sided evanescent interval. For each fixed frequency, the corresponding incident-MGW vertical wavelength $\lambda_{z,\mathrm{MGW,in}}=2\pi/|k_{\rm MGW}(N_1,\omega)|$ is calculated from the dispersion relation, while $H$ is varied. Thus, the horizontal coordinate $d/\lambda_{z,\mathrm{MGW,in}}=4H/\lambda_{z,\mathrm{MGW,in}}$ measures the transition width relative to the fixed incident wavelength. It shows that $I_{\rm MGW,out}$ decreases rapidly as $d/\lambda_{z,\rm MGW,in}$ increases \rev{and falls below $10^{-3}$ when the transition width becomes comparable to the incident vertical wavelength for the frequencies considered}, indicating nearly complete conversion into the reflected SM branch. Over the sharp-transition part of the sampled range, the reflected-MGW fraction approaches a finite frequency-dependent plateau. This plateau increases with $\omega$ over the sampled frequencies, so the higher-frequency cases retain a larger same-branch MGW component, whereas the lower-frequency cases undergo more efficient conversion into the reflected SM branch.

Panels (c,d) of Figure~\ref{fig:one_sided_width_comparison} show the complementary pure-SM incident state at the fiducial parameter values. For the broader transition with $H=0.5$, nearly all of the incident SM energy is converted into the reflected MGW branch. For the sharper transition with $H=0.01$, the same-branch reflected-SM fraction increases with $\omega$, while the reflected-MGW fraction decreases correspondingly. Panel (d) shows that $I_{\rm SM,out}$ decreases rapidly as $d/\lambda_{z,\mathrm{SM,in}}$ increases. Thus, pure SM incidence exhibits the reverse interbranch conversion, from incident SM to reflected MGW, while retaining the same width dependence: broader transitions favor interbranch conversion, whereas sharper transitions retain a larger same-branch reflected component.

\rev{Panels (e,f) of Figure~\ref{fig:one_sided_width_comparison} examine whether the same width dependence persists at much lower relative frequencies. We reduce the Alfv\'en speed to $v_A=3.25\times10^{-4}$ ($\mathcal{A}=5\times10^{-5}$) while retaining the same buoyancy-frequency ratio. The corresponding turning frequencies are $\omega_{\rm c,1}=0.0477$ and $\omega_{\rm c,2}=0.0650$. The frequency scan spans $0.049\leq\omega\leq0.063$, corresponding to $0.0075\lesssim\omega/N_2\lesssim0.0097\simeq10^{-2}$, and remains within the one-sided evanescent interval.} For the broader transition with $H=0.025$, nearly all of the incident energy returns through the reflected SM branch, whereas the sharper transition with $H=5\times10^{-4}$ retains a finite reflected-MGW component. Figure~\ref{fig:one_sided_width_comparison}(f) presents results for three representative frequencies, $\omega=0.049$, $0.056$, and $0.063$. The reflected-MGW fraction $I_{\rm MGW,out}$ decreases rapidly with increasing $d/\lambda_{z,\mathrm{MGW,in}}$, demonstrating that the ratio of the transition-layer width to the incident vertical wavelength governs the redistribution of reflected energy flux. \rev{These low-frequency calculations exhibit the same overall width dependence as the fiducial pure-MGW case, demonstrating that the result is robust. Taken together, the fiducial calculations show that broader transitions favor interbranch conversion in both directions, whereas sharper transitions retain a larger same-branch reflected component. The low-frequency pure-MGW calculation confirms that this width dependence persists at much lower relative frequencies, with the complementary pure-SM calculation showing the corresponding reverse conversion.}

\subsection{Wave scattering in the two-sided propagating regime}
\label{sec:two_sided_basis}

In the two-sided propagating regime, both the MGW and SM branches propagate on either side of the transition layer, allowing the transmitted far field to carry a net energy flux. We therefore return to $v_A=0.1$ and consider the frequency range $\omega_{\rm c,2}<\omega<N_1$. To isolate the two incident channels, we employ two independent incident basis states: one with a purely incident MGW and the other with a purely incident SM wave. 

\begin{figure}[!htbp]
\centering
\begin{minipage}{\linewidth}
\centering
\begin{tikzpicture}
    \node[anchor=south west,inner sep=0] (mgwbasis) at (0,0) {\includegraphics[width=0.95\linewidth]{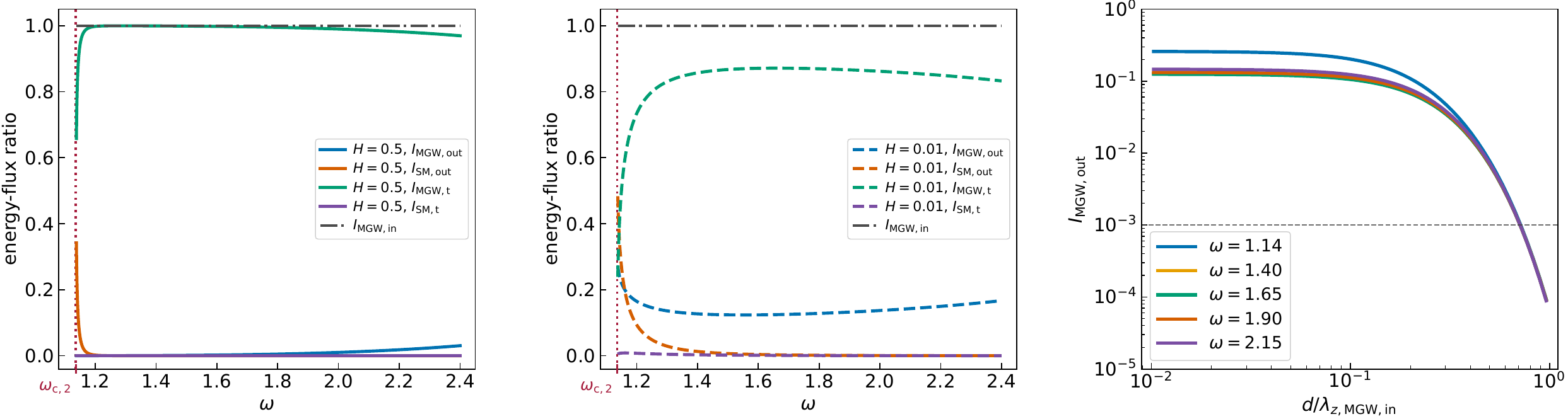}};
    \begin{scope}[x={(mgwbasis.south east)},y={(mgwbasis.north west)}]
        \node[anchor=south west,font=\fontsize{10}{11}\selectfont\bfseries,inner sep=0pt,yshift=3pt] at (0.00,1) {(a)\quad\textnormal{Incident MGW}};
        \node[anchor=south west,font=\fontsize{10}{11}\selectfont\bfseries,inner sep=0pt,yshift=3pt] at (0.343,1) {(b)};
        \node[anchor=south west,font=\fontsize{10}{11}\selectfont\bfseries,inner sep=0pt,yshift=3pt] at (0.686,1) {(c)};
    \end{scope}
\end{tikzpicture}
\par\vspace{6pt}
\begin{tikzpicture}
    \node[anchor=south west,inner sep=0] (smbasis) at (0,0) {\includegraphics[width=0.95\linewidth]{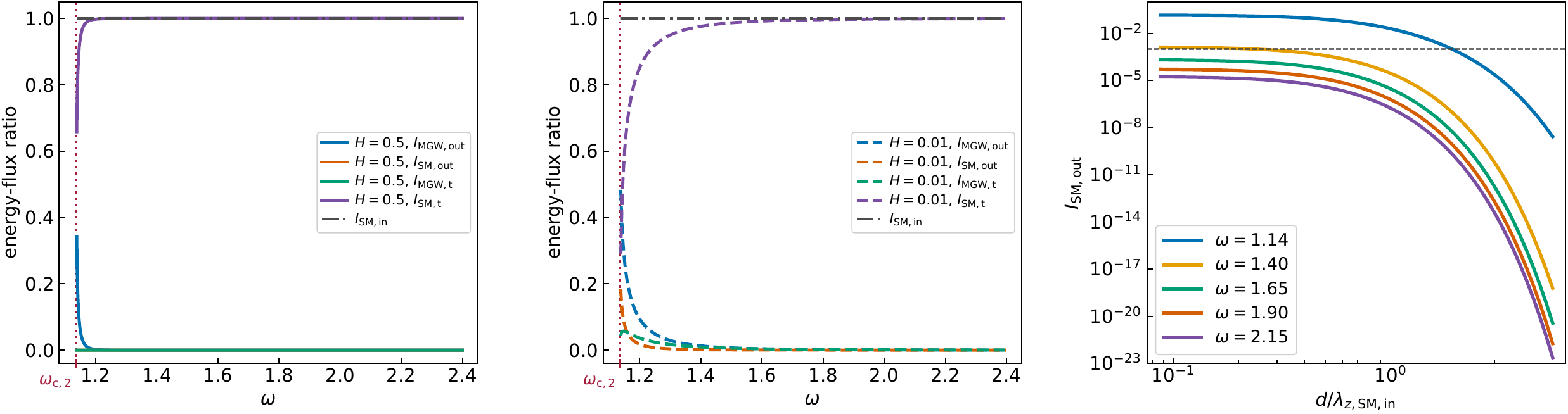}};
    \begin{scope}[x={(smbasis.south east)},y={(smbasis.north west)}]
        \node[anchor=south west,font=\fontsize{10}{11}\selectfont\bfseries,inner sep=0pt,yshift=3pt] at (0.00,1) {(d)\quad\textnormal{Incident SM}};
        \node[anchor=south west,font=\fontsize{10}{11}\selectfont\bfseries,inner sep=0pt,yshift=3pt] at (0.343,1) {(e)};
        \node[anchor=south west,font=\fontsize{10}{11}\selectfont\bfseries,inner sep=0pt,yshift=3pt] at (0.686,1){(f)};
    \end{scope}
\end{tikzpicture}
\end{minipage}
\caption{Finite-width scattering responses for pure MGW and pure SM incidence in the two-sided propagating regime at the fiducial parameter values. Panels (a--c) show pure MGW incidence. (a,b) Reflected MGW (blue), reflected SM (orange), transmitted MGW (green), and transmitted SM (purple) energy-flux fractions versus $\omega$; the prescribed incident fraction $I_{\rm MGW,in}=1$ is shown by the gray dash-dotted line. (c) Same-branch reflected-MGW fraction $I_{\rm MGW,out}$ versus $d/\lambda_{z,\mathrm{MGW,in}}$. Panels (d--f) show pure SM incidence. (d,e) Reflected MGW (blue), reflected SM (orange), transmitted MGW (green), and transmitted SM (purple) energy-flux fractions versus $\omega$; the prescribed incident fraction $I_{\rm SM,in}=1$ is shown by the gray dash-dotted line. (f) Same-branch reflected-SM fraction $I_{\rm SM,out}$ versus $d/\lambda_{z,\mathrm{SM,in}}$. Solid curves in panels (a,d) correspond to $H=0.5$, and dashed curves in panels (b,e) correspond to $H=0.01$. Curves in panels (c,f) correspond to the fixed frequencies indicated in the legends, and the horizontal reference lines mark $10^{-3}$. In panel (f), all curves are shown over the common converged width range shared by the five frequencies. \rev{The red vertical dotted lines in the frequency panels mark the transmitted-side turning frequency $\omega_{\rm c,2}\simeq1.1358$.} All energy-flux fractions are normalized by the prescribed incident flux.}
\label{fig:two_sided_basis_combined}
\end{figure}

For the purely incident MGW case, Figure~\ref{fig:two_sided_basis_combined}(a,b) shows that the scattering behavior depends on both wave frequency and transition-layer width. For the broader transition ($H=0.5$), the scattering is dominated by the transmitted-MGW branch. Only when $\omega$ lies close to $\omega_{\rm c,2}$ does a substantial fraction of the incident energy flux convert into reflected SM waves. As $\omega$ increases away from the turning frequency, the transmitted-MGW fraction rapidly approaches unity, whereas both reflected branches become weak. For the sharper transition ($H=0.01$), reflection is enhanced. Near $\omega_{\rm c,2}$, the incident MGW is partly reflected as an MGW and partly converted into a reflected SM wave, while the remaining energy flux is transmitted mainly as an MGW. At higher frequencies, however, conversion into the SM branch becomes negligible, and the scattering is primarily partitioned between transmitted and reflected MGWs. \rev{This behavior can be understood from the local dispersion relation. Near the critical frequency $\omega_{c,2}$, the vertical wavenumbers of the MGW and SM branches approach each other, facilitating mode coupling. As $\omega$ increases well above $\omega_{c,2}$, the separation between the two branches in vertical wavenumber becomes larger, resulting in greater phase mismatch and less efficient mode conversion.}
The dependence on transition width is quantified in Figure~\ref{fig:two_sided_basis_combined}(c), which shows the same-branch reflected fraction $I_{\rm MGW,out}$ as a function of $d/\lambda_{z,\mathrm{MGW},\mathrm{in}}$ for five representative frequencies, $\omega=1.14$, $1.40$, $1.65$, $1.90$, and $2.15$. The lowest frequency lies just above the transmitted-side turning frequency, $\omega_{\rm c,2}\simeq1.1358$, where mode coupling is strongest. For each frequency, $\lambda_{z,\mathrm{MGW},\mathrm{in}}$ is calculated from the dispersion relation, and the transition width is normalized as $d/\lambda_z=4H/\lambda_z$. For all frequencies, $I_{\rm MGW,out}$ decreases monotonically with increasing $d/\lambda_{z,\mathrm{MGW},\mathrm{in}}$, indicating that same-branch reflection is strongly suppressed once the transition width becomes comparable to or exceeds the vertical wavelength of the incident MGW. In the sharp-interface limit, the reflected-MGW fractions remain similar across different frequencies, except when $\omega$ lies very close to $\omega_{\rm c,2}$, indicating only a weak dependence on frequency.

\rev{For the purely incident SM case, Figure~\ref{fig:two_sided_basis_combined}(d,e) shows that the scattering is dominated by the transmitted-SM branch away from $\omega_{\rm c,2}$. For the broader transition ($H=0.5$), nearly all of the incident energy flux is transmitted as an SM wave, except when $\omega$ lies close to $\omega_{\rm c,2}$, where reflection into the MGW branch becomes appreciable. For the sharper transition ($H=0.01$), reflection into the MGW branch persists over a broader frequency range than in the $H=0.5$ case. The reflected-SM and transmitted-MGW fractions remain small throughout most of the parameter range, becoming appreciable only when $\omega$ approaches $\omega_{\rm c,2}$. Figure~\ref{fig:two_sided_basis_combined}(f) shows the dependence of the same-branch reflected-SM fraction $I_{\rm SM,out}$ on $d/\lambda_{z,\mathrm{SM},\mathrm{in}}$. For each of the displayed frequencies, $I_{\rm SM,out}$ decreases rapidly as the normalized transition width increases.}

\section{Wave scattering at a discontinuous interface}
\label{sec4}

We now take the sharp-interface limit, $H\rightarrow0$, in which the finite-width transition layer reduces to a discontinuous interface. The buoyancy-frequency profile becomes
\begin{equation}
N(z)=
\begin{cases}
N_2\,, & z<0\,,\\
N_1\,, & z>0\,,
\end{cases}
\label{sharp_N_profile}
\end{equation}
with the interface at $z=0$. Region~1 ($z>0$) contains the incident and reflected waves, while region~2 ($z<0$) contains the transmitted field. The discontinuity is confined to $N$, whereas $\rho_0$, $g$, and $\boldsymbol B_0$ remain uniform across the interface. We consider the case $N_2>N_1$ and \rev{examine both the one-sided evanescent and two-sided propagating regimes. In both regimes, we consider pure MGW and pure SM incidence and examine how the scattering response depends on the buoyancy-frequency contrast and the Alfv\'en speed.}

\subsection{Interface Matching and Analytical Scattering Solutions}
\label{sec:sharp_matching}

At a planar interface, temporal and horizontal translational invariance ensure that the wave frequency and horizontal wavenumber remain unchanged. The reflected and transmitted amplitudes are determined by matching the perturbations across the discontinuity, as in related MHD and acoustic interface problems \citep{Stein_1971,Cranmer_2023,LANDAU1987251}. We define the jump across the interface as $[f]^2_1\equiv f_2-f_1$. Continuity of the normal velocity
$v_z=i\omega\xi_z$ requires
$[\xi_z]^2_1=0$.
Continuity of the Lagrangian perturbation of the normal MHD stress gives $\left[p'+\xi_z\frac{\mathrm{d}p_0}{\mathrm{d}z}-\frac{B_0B_z}{4\pi}\right]^2_1=0$.
Using the hydrostatic relation $\mathrm{d}p_0/\mathrm{d}z=-\rho_0g$, together with the continuity of $\xi_z$ and the normal magnetic perturbation $B_z$, the hydrostatic and magnetic terms have vanishing jumps because $\rho_0$, $g$, and $B_0$ are uniform across the interface. The normal-stress condition therefore reduces to
$[p']^2_1=0$, or equivalently, $[h']^2_1=0$.
Integrating the reduced first-order system across the interface further requires continuity of $\Delta$ and $\delta$. The four matching conditions are therefore
\begin{equation}
[\xi_z]^2_1=0\,,\qquad
[h']^2_1=0\,,\qquad
[\Delta]^2_1=0\,,\qquad
[\delta]^2_1=0\,.
\label{connection_1}
\end{equation}

Within each constant-$N$ region, the perturbations are expanded in the local MGW and SM eigenmodes. \rev{The positive vertical-wavenumber magnitudes, $k_{{\rm MGW},1}$ and $k_{{\rm SM},1}$, are used in region~1, where both branches propagate in the frequency ranges considered here. In region~2, the vertical wavenumbers $k_{{\rm MGW},2}$ and $k_{{\rm SM},2}$ are determined from the full dispersion relation and may be either real or complex, depending on the propagation regime. The associated complex modal amplitudes are labeled according to the direction of their energy flux for propagating modes.}

In region~1, where incident and reflected waves coexist, the perturbations can be written as
\begin{align*}
&\xi_{z,1}
= a_1 e^{-ik_{{\rm MGW},1} z}
+ a_2 e^{ik_{{\rm MGW},1}z}
+ a_3e^{-ik_{{\rm SM},1}z}
+ a_4e^{ik_{{\rm SM},1}z}\,,\\
&h_{1}^{\prime}
= (\omega^{2}-N_{1}^{2})
\frac{1}{ik_{{\rm MGW},1}}
\left(-a_1e^{-ik_{{\rm MGW},1} z}
+a_2 e^{ik_{{\rm MGW},1} z}\right)
\\
&\qquad
+(\omega^{2}-N_{1}^{2})
\frac{1}{ik_{{\rm SM},1}}
\left(-a_3 e^{-ik_{{\rm SM},1} z}
+a_4 e^{ik_{{\rm SM},1}z}\right)\,,\\
&\Delta_{1}
= -i k_{{\rm MGW},1}\omega
\left(a_1 e^{-ik_{{\rm MGW},1} z}
-a_2 e^{ik_{{\rm MGW},1} z}\right)
\\
&\qquad
-i k_{{\rm SM},1}\omega
\left(a_3 e^{-ik_{{\rm SM},1}z}
-a_4 e^{ik_{{\rm SM},1}z}\right)\,,\\
&\delta_{1}
= -\omega k_{{\rm MGW},1}^{2}
\left(a_1 e^{-ik_{{\rm MGW},1}z}
+a_2 e^{ik_{{\rm MGW},1}z}\right)
\\
&\qquad
-\omega k_{{\rm SM},1}^{2}
\left(a_3e^{-ik_{{\rm SM},1}z}
+a_4e^{ik_{{\rm SM},1}z}\right)\,,
\end{align*}
where $a_1$, $a_2$, $a_3$, and $a_4$ denote the complex amplitudes of the incident MGW, reflected MGW, reflected SM, and incident SM waves, respectively.

The outgoing field in region~2 may contain both MGW and SM components. \rev{Choosing the phase factors such that both modes carry energy toward $z\rightarrow-\infty$ when they are propagating}, the vertical displacement can be written as
\begin{equation}
\xi_{z,2}
= b_1e^{-ik_{{\rm MGW},2}z}
+b_2e^{ik_{{\rm SM},2}z}\,,
\label{xi_region2}
\end{equation}
where \rev{$b_1$ and $b_2$ are the complex amplitudes of the transmitted-side MGW and SM eigenmodes}, respectively. The corresponding expressions for $h'_2$, $\Delta_2$, and $\delta_2$ follow directly from equations~(\ref{xi})--(\ref{S}).

\rev{In the one-sided evanescent regime, the same modal representation is used with complex vertical wavenumbers. The branches are chosen so that both transmitted solutions decay as $z\rightarrow-\infty$. With the phase convention in equation~(\ref{xi_region2}), this requires $\operatorname{Im}(k_{{\rm MGW},2})>0$ and $\operatorname{Im}(k_{{\rm SM},2})<0$. The transmitted field is spatially evanescent rather than a pair of propagating waves.}

Applying the matching conditions (\ref{connection_1}) at the interface $z=0$ yields
\begin{align}
&a_{1}+a_{2}+a_{3}+a_4 = b_1+b_2\,,
\label{amplitude_match_1}\\
&(\omega^{2}-N_{1}^{2})
\left(
\frac{a_{1}-a_{2}}{k_{{\rm MGW},1}}
+\frac{a_{3}-a_{4}}{k_{{\rm SM},1}}
\right)
\nonumber\\
&\qquad
=(\omega^{2}-N_{2}^{2})
\left(
\frac{b_1}{k_{{\rm MGW},2}}
-\frac{b_2}{k_{{\rm SM},2}}
\right)\,,\\
&(a_{1}-a_{2})k_{{\rm MGW},1}
+(a_{3}-a_{4})k_{{\rm SM},1}
\nonumber\\
&\qquad
=b_1k_{{\rm MGW},2}-b_2k_{{\rm SM},2}\,,\\
&(a_{1}+a_{2})k_{{\rm MGW},1}^{2}
+(a_3+a_4)k_{{\rm SM},1}^{2}
\nonumber\\
&\qquad
=b_1k_{{\rm MGW},2}^{2}
+b_2k_{{\rm SM},2}^{2}\,.
\label{amplitude_match_4}
\end{align}
\rev{These four algebraic matching relations apply to both propagation regimes, provided that the appropriate real or complex vertical wavenumbers are used. In the one-sided evanescent regime, $b_1$ and $b_2$ describe the amplitudes of the two decaying solutions rather than energy-carrying transmitted waves.}

The four interface conditions determine the reflected and transmitted-field amplitudes once the incident amplitudes $a_1$ and $a_4$ are specified. We consider pure MGW and pure SM incidence, defined respectively by $(a_1,a_4)=(1,0)$ and $(a_1,a_4)=(0,1)$.
For each incident state, equations~(\ref{amplitude_match_1})--(\ref{amplitude_match_4}) determine the reflected amplitudes $a_2,a_3$ and the region~2 amplitudes $b_1,b_2$.

Once these amplitudes are known, the energy flux carried by each propagating wave mode can be calculated. For a mode on branch $j\in\{\mathrm{MGW},\mathrm{SM}\}$ in either asymptotic region, let $k_j>0$ denote the corresponding real vertical wavenumber magnitude and write the vertical displacement as
\[
\xi_z^{(j,\sigma)}=C_{j,\sigma}e^{\sigma i k_j z}\,,
\]
where $\sigma=\pm1$. Equation~(\ref{energy}) then gives the wave energy flux
\begin{align}
\frac{S_{j,\sigma}}{\rho_0}
=-\sigma\frac{\omega}{2}
\left(
\frac{v_A^2k_j^3}{k_x^2}
-\frac{N^2-\omega^2}{k_j}
\right)
|C_{j,\sigma}|^2\,.
\label{energy2}
\end{align}
For the two-sided propagating regime, conservation of energy flux requires that the incident flux be equal to the sum of the reflected and transmitted fluxes. Accordingly, the energy-flux fractions, normalized by the total incident flux, satisfy
\begin{equation}
I_{\rm MGW,out}+I_{\rm SM,out}
+I_{\rm MGW,t}+I_{\rm SM,t}
=I_{\rm MGW,in}+I_{\rm SM,in}=1\,.
\label{sharp_flux_closure}
\end{equation}

\subsection{Wave scattering in the one-sided evanescent regime}
\label{sec:one_sided_sharp}

\rev{We first consider the one-sided evanescent regime, $\omega_{\rm c,1}<\omega<\omega_{\rm c,2}$, where $\omega_{\rm c,1}$ and $\omega_{\rm c,2}$ denote the MGW--SM turning frequencies in regions~1 and~2, respectively. In this frequency range, both MGW and SM branches propagate in region~1, whereas the corresponding solutions in region~2 are evanescent. The incident wave is therefore reflected into the two propagating branches in region~1, while the disturbance in region~2 decays away from the interface.}

\rev{For each prescribed incident state, we solve equations~(\ref{amplitude_match_1})--(\ref{amplitude_match_4}) using the decaying solutions in region~2. Since these solutions carry no net time-averaged energy flux into the far field, the incident energy flux is entirely accounted for by the reflected MGW and SM components. The normalized energy-flux fractions consequently satisfy}
\[
\rev{
I_{\rm MGW,out}+I_{\rm SM,out}=1\,.
}
\]
\rev{We consider both pure MGW and pure SM incidence and examine the dependence of the reflected energy-flux partition on the buoyancy-frequency contrast and the Alfv\'en speed.}

\begin{figure}[!htbp]
\centering
\begin{minipage}{0.95\textwidth}
\centering
\begin{minipage}[t]{0.49\linewidth}
\centering
\begin{tikzpicture}
    \node[anchor=south west,inner sep=0] (panela) at (0,0) {\includegraphics[width=\linewidth]{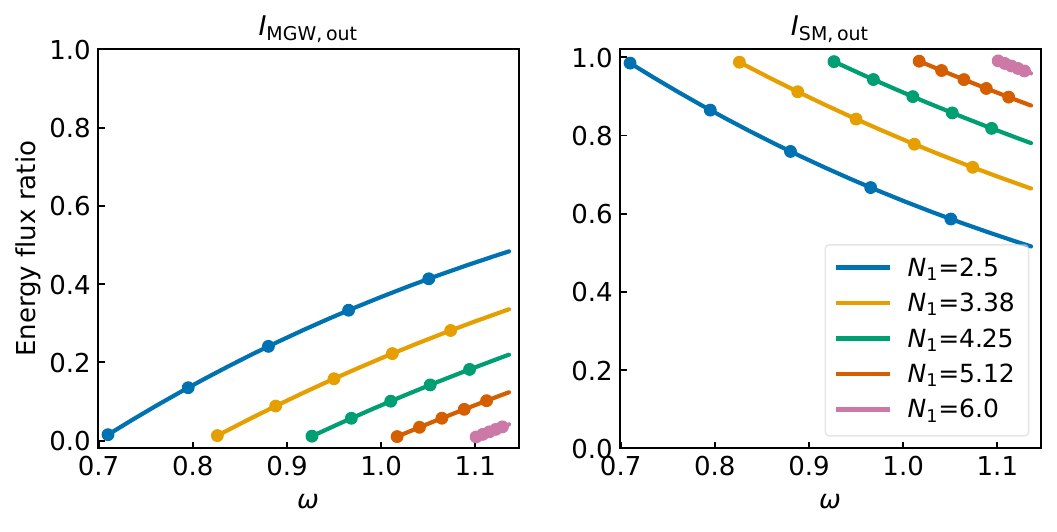}};
    \begin{scope}[x={(panela.south east)},y={(panela.north west)}]
        \node[anchor=south west,font=\fontsize{10}{11}\selectfont\bfseries,inner sep=0pt] at (0,1.02) {(a)\quad\textnormal{Incident MGW}};
    \end{scope}
\end{tikzpicture}
\end{minipage}%
\hfill
\begin{minipage}[t]{0.49\linewidth}
\centering
\begin{tikzpicture}
    \node[anchor=south west,inner sep=0] (panelb) at (0,0) {\includegraphics[width=\linewidth]{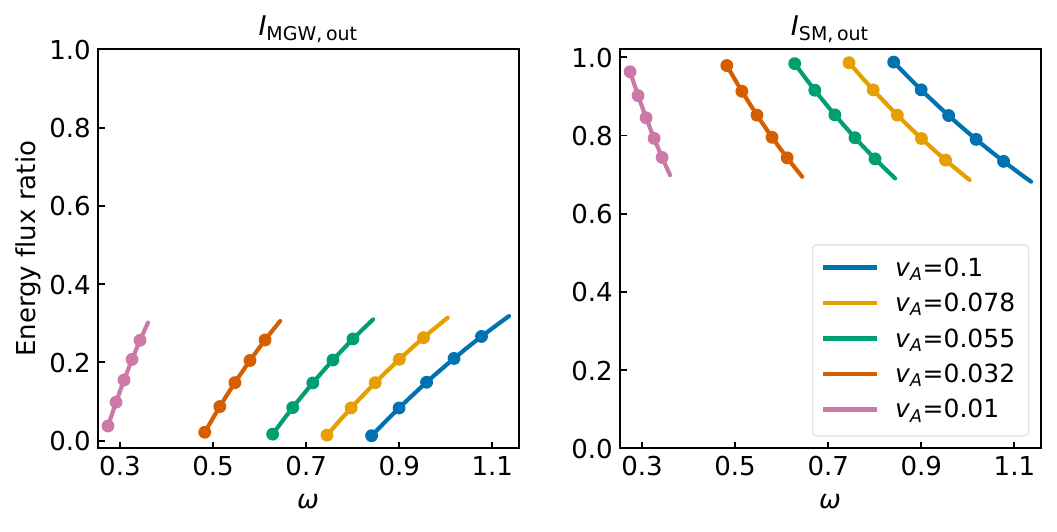}};
    \begin{scope}[x={(panelb.south east)},y={(panelb.north west)}]
        \node[anchor=south west,font=\fontsize{10}{11}\selectfont\bfseries,inner sep=0pt] at (0,1.02) {(b)};
    \end{scope}
\end{tikzpicture}
\end{minipage}
\par\vspace{6pt}

\begin{minipage}[t]{0.49\linewidth}
\centering
\begin{tikzpicture}
    \node[anchor=south west,inner sep=0] (panelc) at (0,0) {\includegraphics[width=\linewidth]{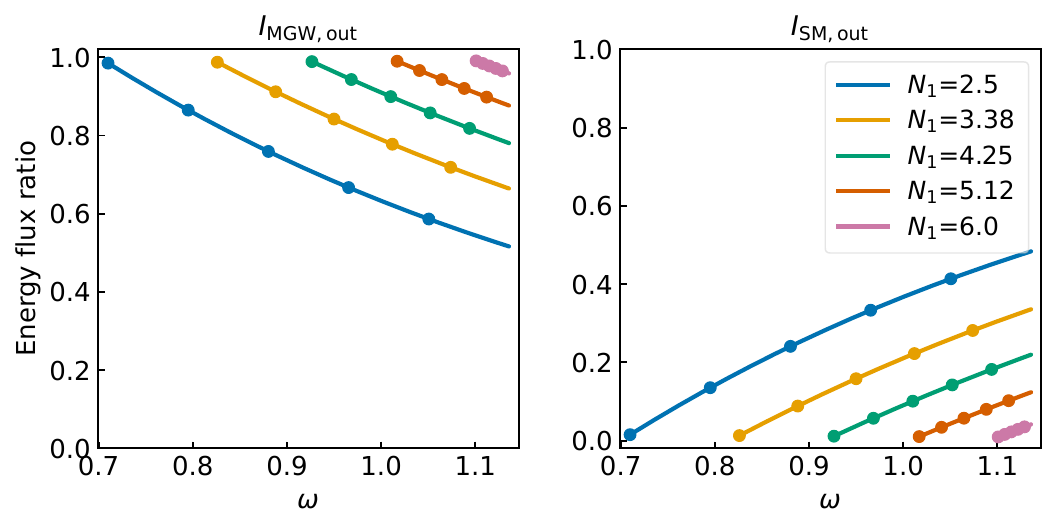}};
    \begin{scope}[x={(panelc.south east)},y={(panelc.north west)}]
        \node[anchor=south west,font=\fontsize{10}{11}\selectfont\bfseries,inner sep=0pt] at (0,1.02) {(c)\quad\textnormal{Incident SM}};
    \end{scope}
\end{tikzpicture}
\end{minipage}%
\hfill
\begin{minipage}[t]{0.49\linewidth}
\centering
\begin{tikzpicture}
    \node[anchor=south west,inner sep=0] (paneld) at (0,0) {\includegraphics[width=\linewidth]{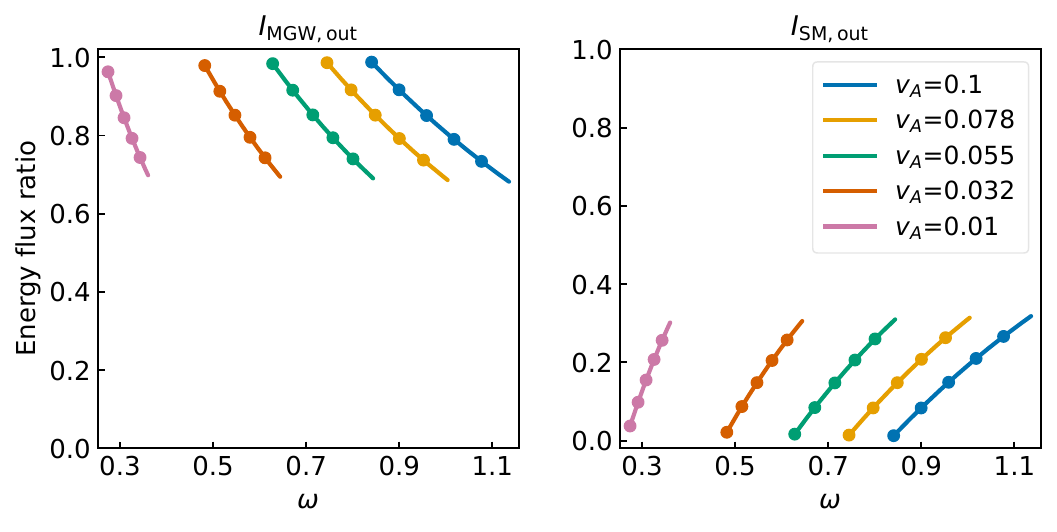}};
    \begin{scope}[x={(paneld.south east)},y={(paneld.north west)}]
        \node[anchor=south west,font=\fontsize{10}{11}\selectfont\bfseries,inner sep=0pt] at (0,1.02) {(d)};
    \end{scope}
\end{tikzpicture}
\end{minipage}
\end{minipage}
\caption{\rev{Energy-flux partition for sharp-interface scattering in the one-sided evanescent regime. The upper row (a,b) and lower row (c,d) show pure MGW and pure SM incidence, respectively. Within each labeled panel, the left and right plots show the reflected-MGW and reflected-SM energy-flux fractions as functions of frequency, respectively. Panels (a,c) vary $N_1$, and panels (b,d) vary $v_A$. For the $N_1$ scan, $N_2=6.5$, $v_A=0.1$, and $k_x=1$. For the $v_A$ scan, $N_1=3.5$, $N_2=6.5$, and $k_x=1$. All energy-flux fractions are normalized by the prescribed incident flux. The frequency ranges are restricted to the one-sided evanescent regime, in which both branches propagate in region~1 while the solutions in region~2 decay away from the interface.}}
\label{fig:one_sided_sharp}
\end{figure}

\rev{Figure~\ref{fig:one_sided_sharp} summarizes the scattering responses with varying frequency $\omega$ for two incident states at different values of $N_1$ (panels a and c) and $v_A$ (panels b and d). The upper and lower rows correspond to pure MGW and pure SM incidence, respectively. For pure MGW incidence, the reflected-MGW fraction increases with increasing frequency $\omega$, whereas the reflected-SM fraction decreases over the frequency ranges shown. In contrast, for pure SM incidence, the reflected-MGW fraction decreases with increasing frequency, while the reflected-SM fraction increases.}

\rev{The parameter scans further illustrate how the partition of reflected energy depends on the background stratification and magnetic-field strength. Varying $N_1$ modifies the buoyancy-frequency contrast across the interface, whereas varying $v_A$ shifts the critical frequencies associated with the MGW and SM branches, thereby changing the frequency range of one-sided evanescence. Mode conversion becomes nearly complete as the wave frequency $\omega$ approaches the critical frequency $\omega_{c,1}$, where the vertical wavenumbers $k_{\rm MGW}$ and $k_{\rm SM}$ merge. Away from this critical frequency, mode conversion becomes less efficient as the separation between the two vertical wavenumbers increases (see Fig.~\ref{disper_figure}). Furthermore, the conversion efficiency generally increases as the buoyancy-frequency contrast across the interface decreases. This trend may be attributed to the decreasing separation between $k_{\rm MGW}$ and $k_{\rm SM}$ with increasing $N_1$ at a fixed frequency $\omega$, which favors mode coupling. Varying $v_A$ primarily shifts the critical frequencies and hence the frequency ranges over which efficient mode conversion occurs. These results demonstrate that, even when the transmitted region does not support propagating waves, the interface can redistribute the incident wave energy between the reflected MGW and SM branches. The conversion efficiency is therefore closely associated with the vertical-wavenumber separation between the two branches, with stronger conversion generally occurring when their wavenumbers are closer.}

\subsection{\rev{Wave scattering in the two-sided propagating regime}}
\label{sec:two_sided_sharp}

\begin{figure}[!htbp]
    \centering
    \begin{tikzpicture}
        \node[anchor=south west,inner sep=0] (figa) at (0,0)
        {\includegraphics[width=0.95\textwidth]{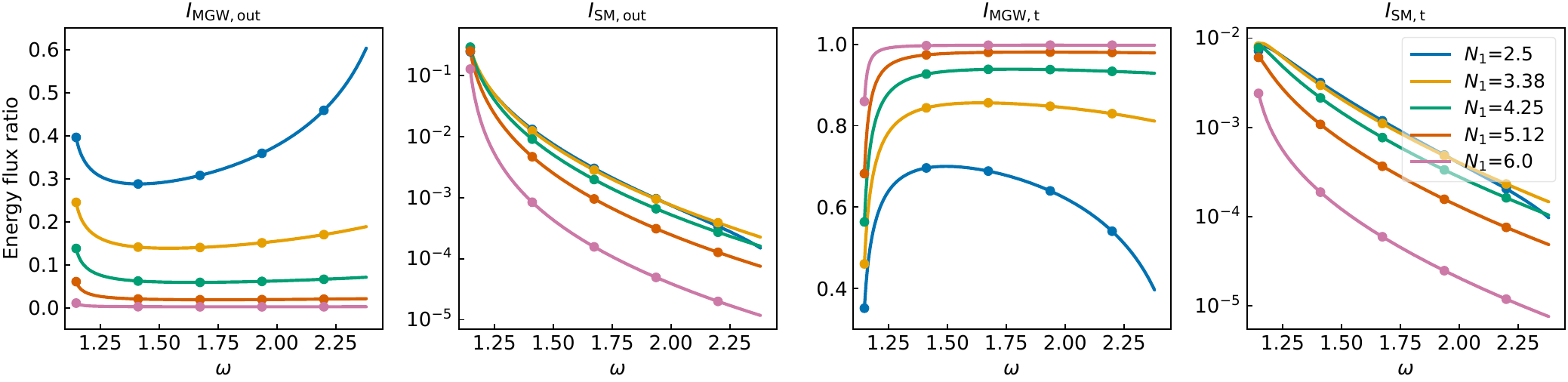}};
        \begin{scope}[x={(figa.south east)},y={(figa.north west)}]
            \node[anchor=north west,font=\bfseries,fill=white,inner sep=1pt]
            at (0.0,1.145) {(a)\quad\textnormal{Incident MGW}};
        \end{scope}
    \end{tikzpicture}

    \vspace{0.5em}

    \begin{tikzpicture}
        \node[anchor=south west,inner sep=0] (figb) at (0,0)
        {\includegraphics[width=0.95\textwidth]{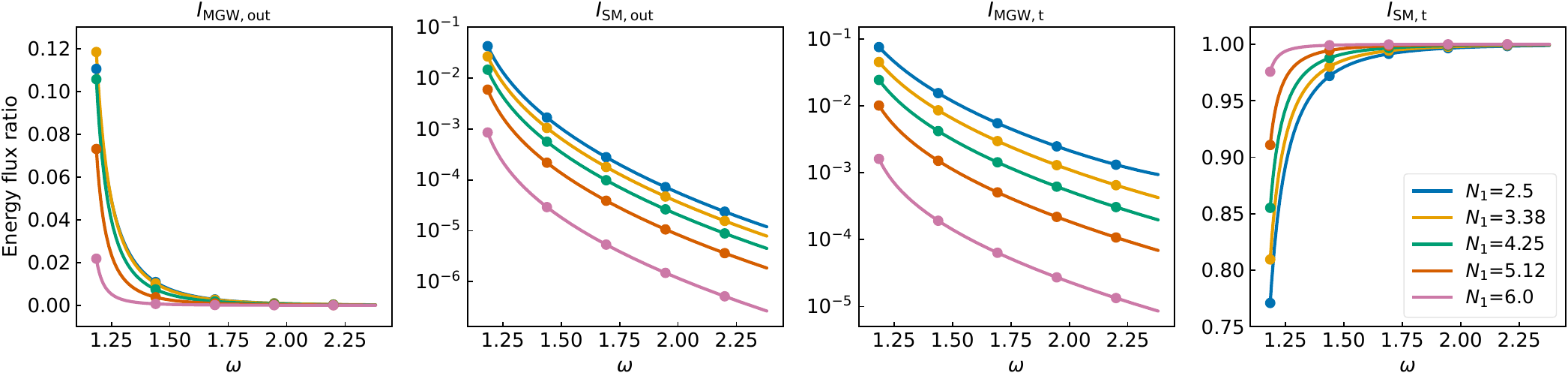}};
        \begin{scope}[x={(figb.south east)},y={(figb.north west)}]
            \node[anchor=north west,font=\bfseries,fill=white,inner sep=1pt]
            at (0.0,1.145) {(b)\quad\textnormal{Incident SM}};
        \end{scope}
    \end{tikzpicture}

    \caption{Effects of buoyancy-frequency contrast on the sharp-interface scattering response \rev{in the two-sided propagating regime}. Panels (a) and (b) show pure MGW and pure SM incidence, respectively. In both rows, the panels show the reflected MGW, reflected SM, transmitted MGW, and transmitted SM energy-flux fractions from left to right. For both incident states, $N_2=6.5$, $v_A=0.1$, and $k_x=1$. The incident-side values of $N_1$ are $2.5$, $3.38$, $4.25$, $5.12$, and $6.0$. All energy-flux fractions are normalized by the corresponding prescribed incident flux. Solid curves show the sharp-interface solutions, and symbols mark selected frequencies on the same curves.}
    \label{fig:N_contrast}
\end{figure}

\rev{We now turn to the two-sided propagating regime, $\omega_{\rm c,2}<\omega<N_1$, in which both MGW and SM branches propagate in both regions.} We first examine the influence of the buoyancy-frequency contrast on the scattering response.
We fix $N_2=6.5$, $k_x=1$, and $v_A=0.1$, while varying $N_1=2.5$, $3.38$, $4.25$, $5.12$, and $6.0$. Figure~\ref{fig:N_contrast}(a) and Figure~\ref{fig:N_contrast}(b) show the results for pure MGW and pure SM incidence, respectively. In both rows, the panels show $I_{\rm MGW,out}$, $I_{\rm SM,out}$, $I_{\rm MGW,t}$, and $I_{\rm SM,t}$ from left to right. For pure MGW incidence, as the buoyancy-frequency contrast $N_2/N_1$ increases, the transmitted-MGW fraction generally decreases, while reflection becomes stronger. The reflected-MGW fraction initially decreases and then increases with increasing frequency $\omega$, whereas the reflected-SM fraction decreases rapidly.
\rev{This non-monotonic behavior may be understood in terms of the vertical-wavenumber mismatch across the interface. When both sides of the interface support propagating waves, transmission into the same wave branch is generally favored when the corresponding vertical wavenumbers on the two sides are closely matched. The wavenumber mismatch depends on both the buoyancy-frequency contrast and the incident frequency. In particular, the difference between the MGW vertical wavenumbers on the two sides initially decreases as $\omega$ increases from $\omega_{c,2}$, but increases again at higher frequencies. This behavior can be seen in Fig.~\ref{disper_figure} by comparing the red and yellow curves. At a fixed frequency, their horizontal separation represents the difference in vertical wavenumber. As $\omega$ increases from $\omega_{c,2}$, the two curves initially approach each other, indicating improved wavenumber matching and hence more efficient MGW transmission. At higher frequencies, as the vertical wavenumber of the yellow branch approaches zero, the separation increases again, reducing the efficiency of transmission into the same branch. This provides a possible explanation for the non-monotonic variation of the reflected-MGW fraction with frequency.
The transmitted-SM fraction remains small throughout the frequency range shown. For a weak buoyancy-frequency contrast, most of the incident MGW energy is transmitted as an MGW, whereas a stronger contrast leads to greater reflection. This behavior also can be understood in terms of the vertical-wavenumber mismatch across the interface. As the buoyancy-frequency contrast increases, the difference between the MGW vertical wavenumbers on the two sides of the interface becomes larger, generally reducing the efficiency of transmission into the same branch and enhancing reflection.}

For pure SM incidence, the transmitted-SM fraction approaches unity as the frequency $\omega$ increases. At lower frequencies, reflection and transmission into the MGW branch become appreciable, particularly for larger buoyancy-frequency contrasts. The reflected-MGW fraction decreases rapidly with increasing frequency, while both $I_{\rm MGW,t}$ and $I_{\rm SM,out}$ also become small at higher frequencies. Thus, increasing the buoyancy-frequency contrast generally enhances reflection and mode conversion, whereas higher-frequency incident SM waves are transmitted predominantly as SM waves. \rev{This behavior can be understood from the dispersion relation shown in Fig.~\ref{disper_figure}. At large vertical wavenumbers $k_z$, the SM branches corresponding to different buoyancy frequencies approach each other, indicating a decreasing vertical-wavenumber mismatch across the interface. This improved wavenumber matching favors efficient transmission of SM waves into the same branch.}

We next examine the effect of the Alfv\'en speed $v_A$ on the sharp-interface scattering response. We fix $N_1=3.5$, $N_2=6.5$, and $k_x=1$, and consider $v_A=0.1$, $0.078$, $0.055$, $0.032$, and $0.01$. The corresponding transmitted-side MGW--SM turning frequencies are $\omega_{\rm c}(N_2,v_A)=1.1358$, $1.0040$, $0.8438$, $0.6442$, and $0.3604$, respectively. Each frequency scan begins at the same offset above its corresponding turning frequency, so changing $v_A$ shifts the scattering response along the frequency axis.

\begin{figure}[!htbp]
    \centering
    \begin{tikzpicture}
        \node[anchor=south west,inner sep=0] (figa) at (0,0)
        {\includegraphics[width=0.95\textwidth]{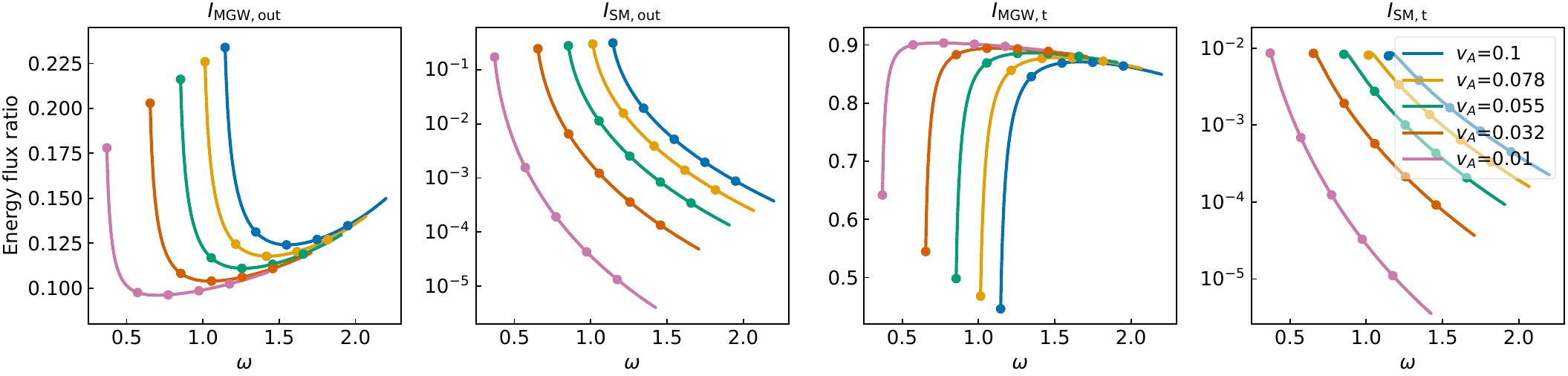}};
        \begin{scope}[x={(figa.south east)},y={(figa.north west)}]
            \node[anchor=north west,font=\bfseries,fill=white,inner sep=1pt]
            at (0.0,1.145) {(a)\quad\textnormal{Incident MGW}};
        \end{scope}
    \end{tikzpicture}

    \vspace{0.5em}

    \begin{tikzpicture}
        \node[anchor=south west,inner sep=0] (figb) at (0,0)
        {\includegraphics[width=0.95\textwidth]{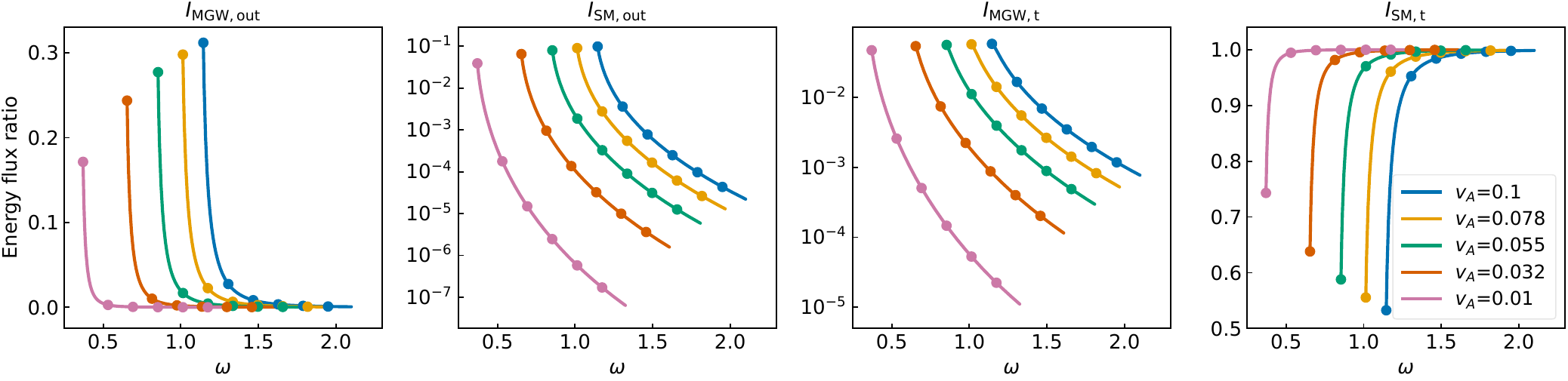}};
        \begin{scope}[x={(figb.south east)},y={(figb.north west)}]
            \node[anchor=north west,font=\bfseries,fill=white,inner sep=1pt]
            at (0.0,1.145) {(b)\quad\textnormal{Incident SM}};
        \end{scope}
    \end{tikzpicture}

    \caption{Effects of Alfv\'en speed on the sharp-interface scattering response \rev{in the two-sided propagating regime}. Panels (a) and (b) show pure MGW and pure SM incidence, respectively. In both rows, the panels show the reflected MGW, reflected SM, transmitted MGW, and transmitted SM energy-flux fractions from left to right. For both incident states, $N_1=3.5$, $N_2=6.5$, and $k_x=1$. The adopted Alfv\'en speeds are $v_A=0.1$, $0.078$, $0.055$, $0.032$, and $0.01$, and each frequency scan uses the same offset above its corresponding turning frequency $\omega_{\rm c}(N_2,v_A)$. All energy-flux fractions are normalized by the corresponding prescribed incident flux. Solid curves show the sharp-interface solutions, and symbols mark selected frequencies on the same curves.}
    \label{fig:va_dependence}
\end{figure}

Figure~\ref{fig:va_dependence}(a) shows the results for pure MGW incidence. From left to right, the panels show $I_{\rm MGW,out}$, $I_{\rm SM,out}$, $I_{\rm MGW,t}$, and $I_{\rm SM,t}$. At comparable offsets above the turning frequency, decreasing $v_A$ favors same-branch MGW transmission and reduces the reflected and mode-converted fractions. The reflected-MGW fraction decreases from its near-turning value, reaches a broad minimum, and then increases gradually with $\omega$, whereas $I_{\rm SM,out}$ and $I_{\rm SM,t}$ decrease rapidly away from the turning region. \rev{This behavior is consistent with the frequency-dependent interface matching described above, while the variation of $v_A$ shifts both the MGW--SM turning frequency and the location of the minimum.}

Figure~\ref{fig:va_dependence}(b) shows the corresponding results for pure SM incidence, with the same panel order as in panel (a). Decreasing $v_A$ similarly favors same-branch SM transmission and reduces reflection and interbranch conversion. The reflected-MGW, transmitted-MGW, and reflected-SM fractions are largest near the turning region and decrease rapidly as $\omega$ moves away from it.

\begin{figure}[!htbp]
    \centering

    \begin{tikzpicture}
        \node[anchor=south west,inner sep=0] (figa) at (0,0) {\includegraphics[width=\textwidth]{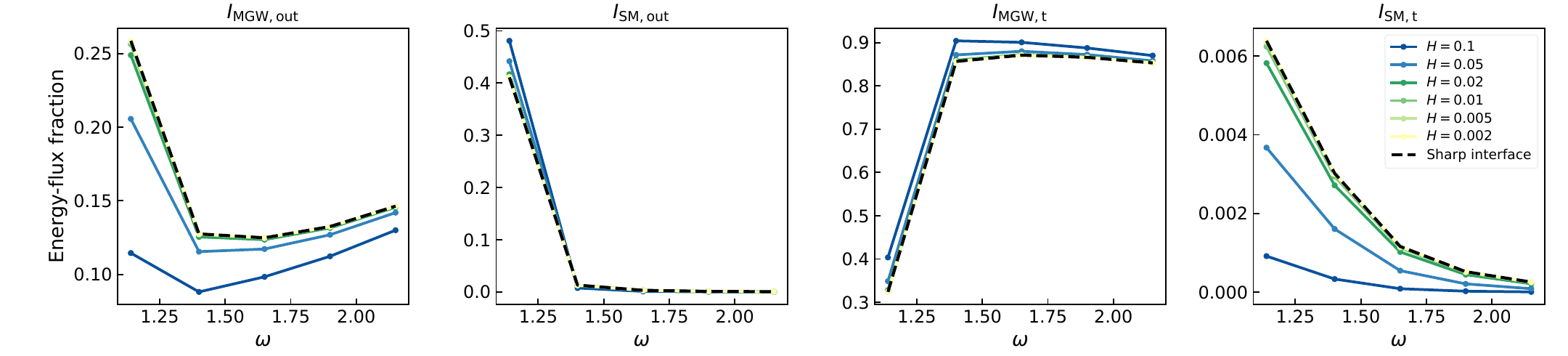}};
        \begin{scope}[x={(figa.south east)},y={(figa.north west)}]
            \node[anchor=south west,font=\bfseries,inner sep=0pt,yshift=3pt] at (-0.02,1) {(a)\quad\textnormal{Incident MGW: sharp-interface limit}};
        \end{scope}
    \end{tikzpicture}

    \vspace{0.5em}

    \begin{tikzpicture}
        \node[anchor=south west,inner sep=0] (figb) at (0,0) {\includegraphics[width=\textwidth]{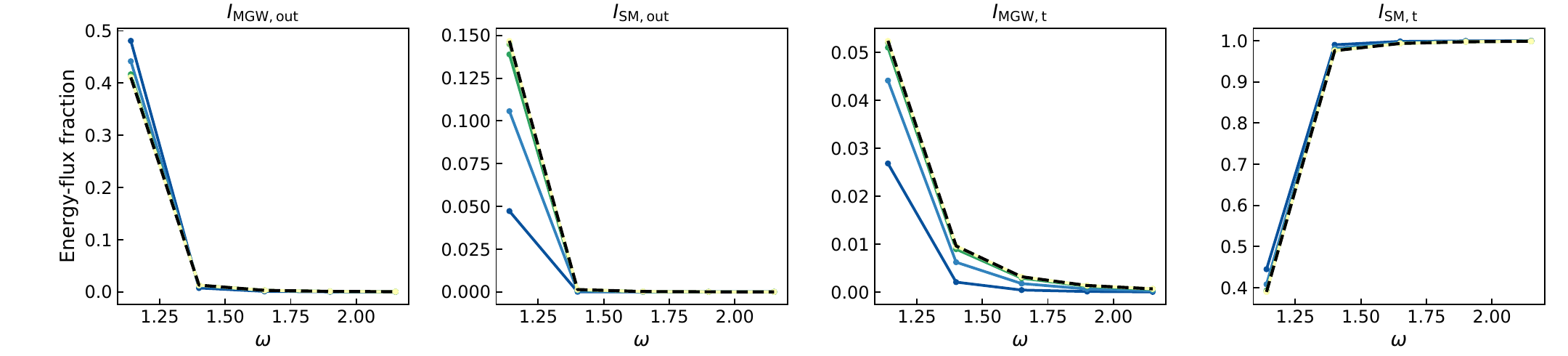}};
        \begin{scope}[x={(figb.south east)},y={(figb.north west)}]
            \node[anchor=south west,font=\bfseries,inner sep=0pt,yshift=3pt] at (-0.02,1) {(b)\quad\textnormal{Incident SM: sharp-interface limit}};
        \end{scope}
    \end{tikzpicture}

    \vspace{0.8em}

    \begin{tikzpicture}
        \node[anchor=south west,inner sep=0] (figc) at (0,0) {\includegraphics[width=\textwidth]{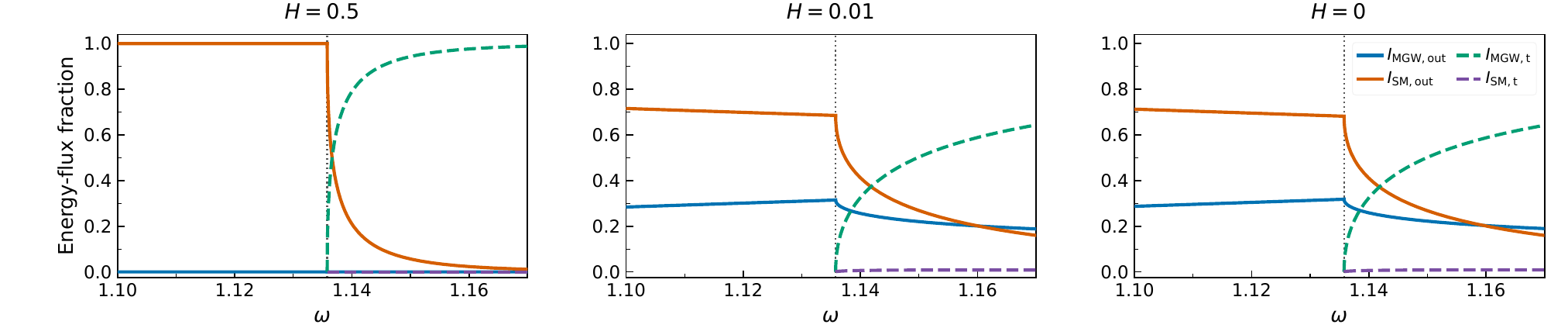}};
        \begin{scope}[x={(figc.south east)},y={(figc.north west)}]
            \node[anchor=south west,font=\bfseries,inner sep=0pt,yshift=3pt] at (-0.02,1) {(c)\quad\textnormal{Incident MGW: turning-frequency connection}};
        \end{scope}
    \end{tikzpicture}

    \vspace{0.5em}

    \begin{tikzpicture}
        \node[anchor=south west,inner sep=0] (figd) at (0,0) {\includegraphics[width=\textwidth]{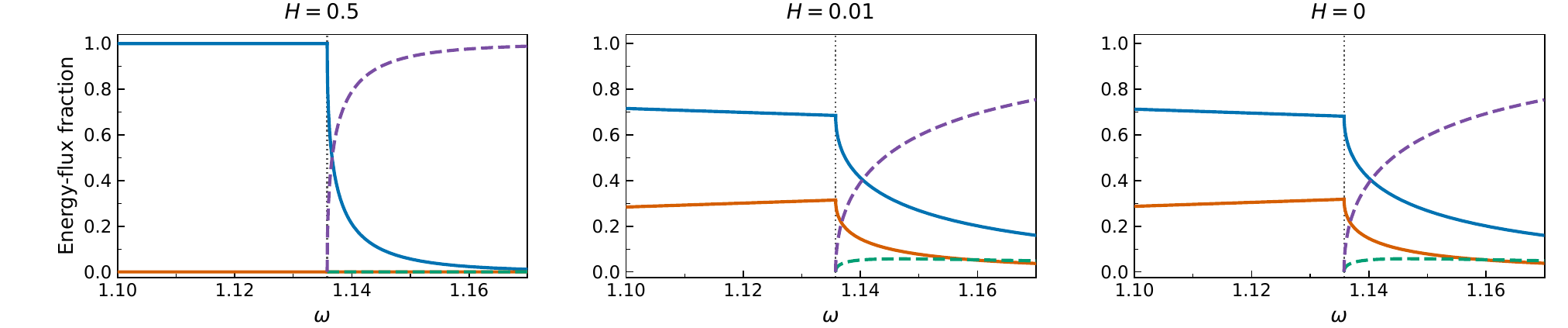}};
        \begin{scope}[x={(figd.south east)},y={(figd.north west)}]
            \node[anchor=south west,font=\bfseries,inner sep=0pt,yshift=3pt] at (-0.02,1) {(d)\quad\textnormal{Incident SM: turning-frequency connection}};
        \end{scope}
    \end{tikzpicture}

    \caption{\rev{Limiting behavior of the scattering energy-flux fractions for $N_1=3.5$, $N_2=6.5$, $v_A=0.1$, and $k_x=1$. Panels (a,b) show the scattering fractions for pure MGW and pure SM incidence, respectively, in the two-sided propagating regime. The four columns correspond to reflected MGW, reflected SM, transmitted MGW, and transmitted SM fractions. Colors indicate different transition-layer widths $H$, while black dashed lines represent the sharp-interface limit. Panels (c,d) show the corresponding scattering fractions across the one-sided evanescent and two-sided propagating regimes for $H=0.5$, $H=0.01$, and the sharp-interface limit (left to right). Vertical dotted lines mark $\omega_{\rm c,2}\simeq1.1358$. Colors distinguish the wave components, while solid and dashed lines indicate reflection and transmission, respectively. All fractions are normalized by the incident energy flux.}}
    \label{fig:limiting_solutions}
\end{figure}

\rev{Wave scattering across a sharp interface can be regarded as the limiting case of a finite-width transition layer as $H\to 0$. To verify this convergence, we performed additional sensitivity tests by progressively decreasing the transition-layer scale $H$. Panels (a) and (b) of Fig.~\ref{fig:limiting_solutions} show the scattering responses as $H$ decreases from 0.1 to 0.002 for the cases in which both sides of the interface support propagating waves. The results show that the scattering coefficients approach those of the sharp-interface solution as $H$ decreases, with good agreement achieved for sufficiently small $H$. In contrast, appreciable deviations are observed for larger values of $H$. To further examine this convergence across the one-sided evanescent and two-sided propagating regimes, we compare the scattering responses over a frequency range spanning both regimes for three different transition-layer widths in panels (c) and (d). For the chosen parameters, mode conversion is generally favored in the one-sided evanescent regime, whereas transmission into the same wave branch dominates in the two-sided propagating regime. The results for $H=0.01$ closely agree with the sharp-interface limit, while significant deviations are observed for the wider transition layer with $H=0.5$.}

\subsection{Wave scattering for mixed incident MGW--SM states}
\rev{We next consider coherent mixed MGW--SM incidence, in which both $a_1$ and $a_4$ are nonzero, to examine how the incident wave composition and relative phase influence the partition of energy among the reflected and transmitted branches.} After normalization by the total incident energy flux, the incident composition is specified by the SM energy-flux fraction $I_{\rm SM,in}$, with $I_{\rm MGW,in}=1-I_{\rm SM,in}$. For $0<I_{\rm SM,in}<1$, the relative phase of the two incident components is defined as
\begin{equation}
\phi_{\rm in}=\arg(a_4)-\arg(a_1)\,.
\label{eq:incident_phase}
\end{equation}
The limits $I_{\rm SM,in}=0$ and $I_{\rm SM,in}=1$ correspond to pure MGW and pure SM incidence, respectively, and their scattering responses are independent of $\phi_{\rm in}$. For each prescribed incident composition and phase, equations~(\ref{amplitude_match_1})--(\ref{amplitude_match_4}) determine the reflected amplitudes $a_2,a_3$ and transmitted amplitudes $b_1,b_2$, while equation~(\ref{energy2}), together with normalization by the total incident flux, gives the corresponding energy-flux fractions. \rev{Each outgoing amplitude is a linear combination of the two incident amplitudes, so its squared modulus contains phase-dependent interference terms.} The energy partition therefore depends on both $I_{\rm SM,in}$ and $\phi_{\rm in}$.

\begin{figure}[ht!]
\centering

\begin{tikzpicture}
\node[anchor=south west,inner sep=0] (imgA) at (0,0)
{\includegraphics[width=0.6\textwidth]{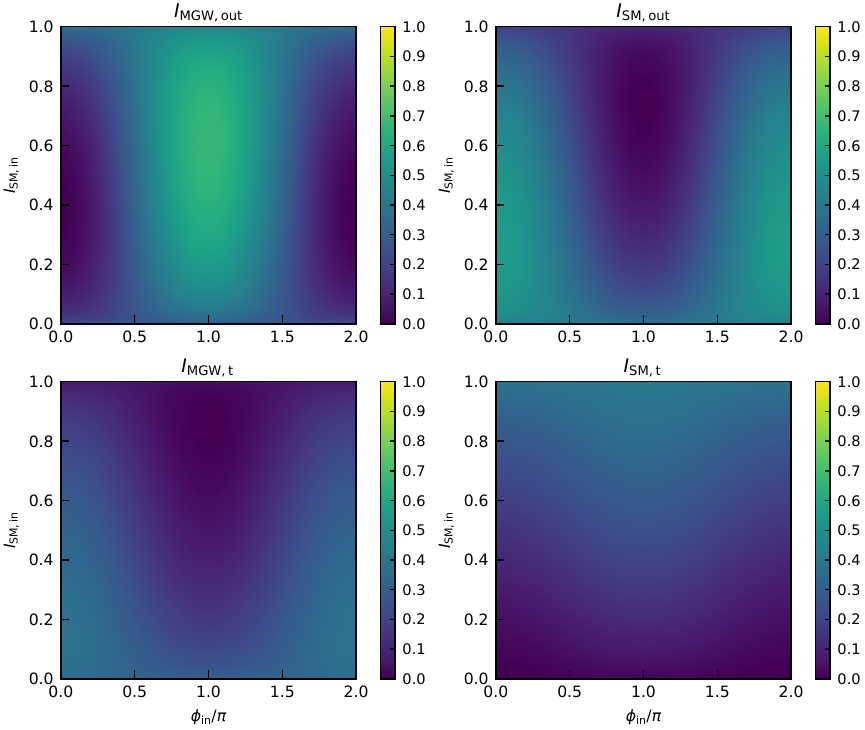}};
\begin{scope}[x={(imgA.south east)},y={(imgA.north west)}]
\node[anchor=north west,font=\bfseries,fill=white,inner sep=1pt] at (0.0,1.05) {(a)\quad\textnormal{Incident composition and phase ($\omega=1.14$)}};
\end{scope}
\end{tikzpicture}

\vspace{0.5em}

\begin{tikzpicture}
\node[anchor=south west,inner sep=0] (imgB) at (0,0)
{\includegraphics[width=0.55\textwidth]{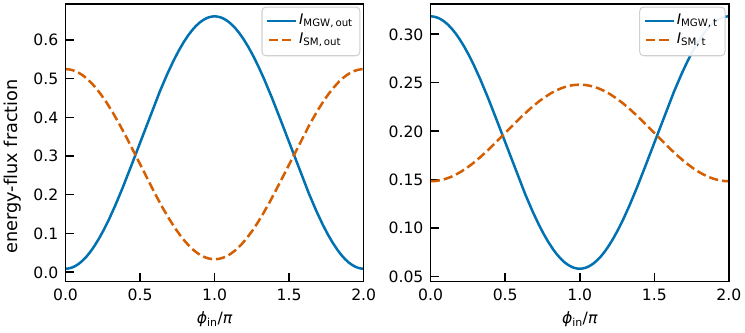}};
\begin{scope}[x={(imgB.south east)},y={(imgB.north west)}]
\node[anchor=north west,font=\bfseries,fill=white,inner sep=1pt] at (0.0,1.15) {(b)\quad\textnormal{Equal incident energy fractions ($\omega=1.14$)}};
\end{scope}
\end{tikzpicture}

\caption{Phase-dependent energy-flux partition for coherent incident MGW--SM mixtures in the sharp-interface, two-sided propagating regime at $\omega=1.14$. (a) Four-panel maps of the reflected-MGW, reflected-SM, transmitted-MGW, and transmitted-SM energy-flux fractions as functions of the incident-SM energy-flux fraction $I_{\rm SM,in}$ and the incident relative phase $\phi_{\rm in}$. The limits $I_{\rm SM,in}=0$ and $I_{\rm SM,in}=1$ correspond to pure MGW and pure SM incidence, respectively. All four maps use the same color scale. (b) Reflected energy-flux fractions (left) and transmitted energy-flux fractions (right) over a full phase cycle for equal incident energy fractions, $I_{\rm MGW,in}=I_{\rm SM,in}=0.5$. All flux fractions are normalized by the total incident energy flux. The remaining parameters are $N_1=3.5$, $N_2=6.5$, $v_A=0.1$, and $k_x=1$.}
\label{fig:phase_partition}
\end{figure}

We adopt $N_1=3.5$, $N_2=6.5$, $v_A=0.1$, and $k_x=1$. Figure~\ref{fig:phase_partition}(a) shows the four outgoing energy-flux fractions over the parameter space $0\leq I_{\rm SM,in}\leq1$ and $0\leq\phi_{\rm in}<2\pi$ at $\omega=1.14$, slightly above the transmitted-side turning frequency $\omega_{\rm c,2}\simeq1.1358$. The phase dependence vanishes in the pure-incident limits ($I_{\rm SM,in}=0$ or $1$), but becomes pronounced for mixed incident states. For incident MGW and SM components that are approximately in phase, increasing $I_{\rm SM,in}$ increases the transmitted-SM fraction while reducing the transmitted-MGW fraction. This trend indicates that incident SM waves preferentially remain on the SM branch upon transmission, whereas incident MGWs preferentially remain on the MGW branch. The reflected energy flux is predominantly partitioned into the SM branch, while the reflected-MGW fraction remains comparatively small. When the incident MGW and SM components are approximately out of phase, increasing $I_{\rm SM,in}$ produces a similar trend in the transmitted components, with the transmitted-SM fraction increasing at the expense of the transmitted-MGW fraction. However, the energy partition in the reflected waves is reversed: the reflected-MGW fraction is enhanced, whereas the reflected-SM fraction is reduced. Consequently, the transmitted-SM fraction is larger for out-of-phase incidence, while reflection is preferentially directed into the MGW branch.

Figure~\ref{fig:phase_partition}(b) further illustrates this phase dependence for equal incident energy fractions, $I_{\rm MGW,in}=I_{\rm SM,in}=0.5$. As $\phi_{\rm in}$ varies from $0$ to $\pi$, $I_{\rm MGW,out}$ increases from approximately $0.009$ to $0.661$, while $I_{\rm SM,out}$ decreases from approximately $0.525$ to $0.033$. Over the same phase interval, $I_{\rm MGW,t}$ decreases from approximately $0.318$ to $0.058$, whereas $I_{\rm SM,t}$ increases from approximately $0.148$ to $0.248$. Thus, the relative phase of the incident MGW and SM components can strongly redistribute energy among the reflected and transmitted channels even when the incident energy fractions are fixed. Compared with the in-phase case, out-of-phase incidence favors reflection into the MGW branch and transmission into the SM branch, while suppressing reflection into the SM branch and transmission into the MGW branch.

\begin{figure}[ht!]
\centering

\begin{tikzpicture}
\node[anchor=south west,inner sep=0] (imgA165) at (0,0)
{\includegraphics[width=0.6\textwidth]{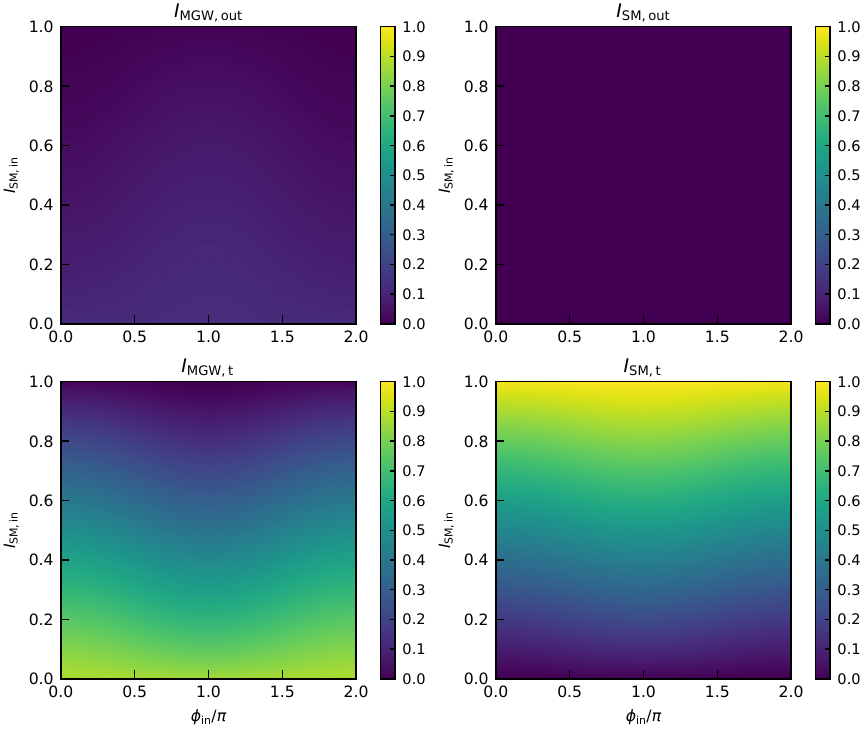}};
\begin{scope}[x={(imgA165.south east)},y={(imgA165.north west)}]
\node[anchor=north west,font=\bfseries,fill=white,inner sep=1pt] at (0.0,1.05) {(a)\quad\textnormal{Incident composition and phase ($\omega=1.65$)}};
\end{scope}
\end{tikzpicture}

\vspace{0.5em}

\begin{tikzpicture}
\node[anchor=south west,inner sep=0] (imgB165) at (0,0)
{\includegraphics[width=0.55\textwidth]{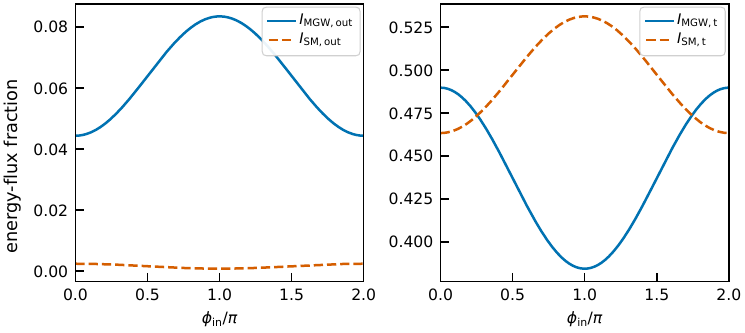}};
\begin{scope}[x={(imgB165.south east)},y={(imgB165.north west)}]
\node[anchor=north west,font=\bfseries,fill=white,inner sep=1pt] at (0.0,1.15) {(b)\quad\textnormal{Equal incident energy fractions ($\omega=1.65$)}};
\end{scope}
\end{tikzpicture}

\caption{Phase-dependent energy-flux partition for coherent incident MGW--SM mixtures in the sharp-interface, two-sided propagating regime at $\omega=1.65$, farther from the MGW--SM turning frequency. (a) Four-panel maps of the reflected-MGW, reflected-SM, transmitted-MGW, and transmitted-SM energy-flux fractions as functions of $I_{\rm SM,in}$ and $\phi_{\rm in}$. The same color scale as in Figure~\ref{fig:phase_partition}(a) is used. (b) Reflected energy-flux fractions (left) and transmitted energy-flux fractions (right) over a full phase cycle for equal incident energy fractions, $I_{\rm MGW,in}=I_{\rm SM,in}=0.5$. All flux fractions are normalized by the total incident energy flux. The remaining parameters are $N_1=3.5$, $N_2=6.5$, $v_A=0.1$, and $k_x=1$.}
\label{fig:phase_partition_omega165}
\end{figure}

To examine the behavior farther from the turning region, we repeat the same analysis at $\omega=1.65$ in Figure~\ref{fig:phase_partition_omega165}. Compared with the near-turning case at $\omega=1.14$, the reflected fractions are substantially reduced at $\omega=1.65$, and the energy flux is carried predominantly by the transmitted waves. Increasing $I_{\rm SM,in}$ again leads to an increase in $I_{\rm SM,t}$ and a corresponding decrease in $I_{\rm MGW,t}$, consistent with the tendency of incident SM and MGW waves to remain on their respective branches after transmission. Despite the much weaker reflections, the transmitted energy fractions retain a clear dependence on the incident phase $\phi_{\rm in}$. In particular, out-of-phase incidence favors transmission into the SM branch, whereas in-phase incidence favors transmission into the MGW branch. Thus, although the overall scattering becomes increasingly transmission-dominated away from the turning frequency, phase-dependent energy redistribution between the transmitted MGW and SM channels remains significant.


\section{Conclusions}\label{sec6}

We have investigated linear scattering between magnetogravity waves (MGWs) and slow magnetosonic (SM) waves across a rapid buoyancy-frequency transition in a local magneto-Boussinesq model with a uniform vertical magnetic field. The transition is modeled by a hyperbolic-tangent buoyancy-frequency profile, with sharpness measured by the ratio of its nominal width to the branch-dependent vertical wavelength, $d/\lambda_z$. Using the full local wave dynamics, the scattering behavior naturally divides into two frequency regimes: a one-sided evanescent regime, in which only decaying solutions exist beyond the transition, and a two-sided propagating regime, in which both MGW and SM branches remain propagating in the asymptotic regions.

In the one-sided evanescent regime, we consider both pure MGW and pure SM incidence. The transmitted region supports only evanescent disturbances and therefore carries no net time-averaged energy flux into the far field. Consequently, all incident energy is reflected, while the transition width controls its partition between the same-branch and converted branches. For pure MGW incidence, the reflected-MGW fraction is negligible for the broader fiducial transition ($H=0.5$), indicating nearly complete conversion into the reflected SM branch. In contrast, for the sharper transition ($H=0.01$), a substantial fraction of the incident energy remains in the reflected-MGW branch. The complementary pure-SM calculations exhibit analogous behavior: the broader transition converts nearly all of the incident SM energy into reflected MGWs, whereas sharper transitions retain a larger same-branch reflected-SM component. Similar trends are also found across the low-frequency portion of the pure-MGW regime. These results demonstrate that the sensitivity of wave scattering to transition sharpness is not confined to a particular frequency range, but is instead a generic property of the MGW--SM conversion process. More generally, the normalized transition width $d/\lambda_z$ provides a useful measure of departure from the slowly varying-background limit. When $d/\lambda_z\gtrsim1$, interbranch conversion is highly efficient, with most of the reflected energy transferred to the opposite wave branch. As $d/\lambda_z$ decreases below unity, same-branch reflection becomes progressively more important, and an increasing fraction of the reflected energy remains in the original incident branch.

In the two-sided propagating regime, we examine reflection, transmission, and mode conversion for both pure MGW and pure SM incidence. We find that the scattering behavior depends on both wave frequency and transition width. Away from the turning frequency, broader transitions favor same-branch transmission for both incident MGW and SM waves. In contrast, sharp transitions produce appreciable same-branch MGW reflection for pure MGW incidence, whereas the corresponding same-branch reflection remains weak for pure SM incidence. As the wave frequency approaches the turning frequency, mode conversion becomes significant for both broad and sharp transitions. \rev{For each fixed model and incident state, the reflected energy-flux fraction in each branch approaches the same limit from either side of $\omega_{\rm c,2}$.} The scattering behavior can also be characterized by the ratio of the transition width to the incident vertical wavelength. \rev{For both incident branches, the same-branch reflected fraction decreases rapidly once the transition width becomes comparable to or exceeds the incident vertical wavelength, $d/\lambda_z\gtrsim1$, whereas sharper transitions with $d/\lambda_z\lesssim1$ retain a larger same-branch reflected component.}

The sharp-transition limit of the continuous model corresponds to the discontinuous-interface case as $H\rightarrow0$. We therefore further investigate this limiting case, for which analytical solutions for the wave-scattering problem can be obtained. Using the discontinuous-interface model, we examine the effects of wave frequency, buoyancy-frequency contrast, and Alfv\'en speed on the scattering of purely incident MGW and SM waves. \rev{In the one-sided evanescent regime, all incident wave energy is reflected and redistributed between the MGW and SM branches. Mode conversion is generally favored when the vertical wavenumbers of the two branches are close, whereas reflection into the same branch becomes significant as their wavenumber separation increases.}
In the two-sided propagating regime, increasing the buoyancy-frequency contrast generally enhances same-branch reflection while suppressing same-branch transmission. Reflection and transmission into the opposite branch are typically weak except when the wave frequency lies close to the turning frequency. Near the turning frequency, however, mode conversion becomes significant, and a substantial fraction of the incident energy can be transferred into the opposite-branch reflected wave. The Alfv\'en speed also influences the scattering behavior. \rev{In the two-sided propagating regime,} decreasing $v_A$ favors same-branch transmission and suppresses mode conversion into the reflected opposite branch. Nevertheless, the overall scattering trends remain qualitatively similar over the range of Alfv\'en speeds considered, indicating that the fundamental conversion mechanism is robust.

Finally, we have investigated wave scattering for mixed incident MGW--SM states at a discontinuous interface. The purely incident MGW and SM states considered above correspond to limiting cases of these more general mixed states. We find that the scattering behavior depends not only on the incident energy partition between the two branches, but also sensitively on their relative phase. At fixed incident energy fractions, varying the relative phase can strongly redistribute energy between the reflected MGW and SM channels as well as between the transmitted MGW and SM channels. In particular, compared with the in-phase case, out-of-phase incidence favors reflection into the MGW branch and transmission into the SM branch, while suppressing reflection into the SM branch and transmission into the MGW branch. The phase dependence is most pronounced for mixed incident states and vanishes in the pure-MGW and pure-SM limits. These results demonstrate that the relative phase between the incident MGW and SM components acts as an additional control parameter governing the partition of wave energy among the scattering channels.

In this work, we have demonstrated that the transition width plays a key role in governing the scattering and mode conversion of magnetohydrodynamic waves. \rev{In the one-sided evanescent regime, broader transitions favor conversion into the opposite reflected branch, whereas sharper transitions retain a larger same-branch reflected component. In the two-sided propagating regime, broader transitions favor same-branch transmission away from the turning frequency.} Such local scattering processes may influence magnetic wave trapping, damping, and the observable properties of mixed modes in evolved stars. \rev{In stellar interiors, buoyancy frequency and magnetic field strength often vary over finite spatial scales rather than changing discontinuously at interfaces.} The present results therefore suggest that localized transition layers may act as partial reflectors and mode-conversion regions for magnetogravity waves propagating through magnetized radiative zones. Repeated scattering at such transitions could modify the propagation and trapping of wave energy, alter the coupling between p- and g-mode cavities, and contribute to the suppression or damping of dipolar mixed modes observed in red giants. The phase-dependent scattering identified here may also affect the partition of wave energy among different branches and thereby influence the distribution of oscillation amplitudes. The present analysis is nevertheless restricted to a local, linear, nondissipative model with a uniform vertical magnetic field. Future work should extend the framework to include rotation, magnetic-field curvature, compressibility, realistic magnetic geometries, and dissipative effects. Incorporating the resulting scattering relations into global stellar-oscillation calculations will be essential for assessing the observational signatures of magnetic mode conversion and wave trapping in evolved stars.

\begin{acknowledgments}
We thank the reviewer for the insightful suggestions, which have helped improve the quality and clarity of the manuscript. This work was supported by the National SKA Program of China (Grant No. 2022SKA0120101), the National Key R\&D Program of China (No. 2020YFC2201200), research grants from the China Manned Space Project (Nos. CMSCSST-2021-B09, CMSCSST-2021-B12, and CMS-CSST-2021-A10), and the opening fund of the State Key Laboratory of Lunar and Planetary Sciences at Macau University of Science and Technology (Macau FDCT Grant No. SKL-LPS(MUST)-2021-2023). C.Y. was supported by the National Natural Science Foundation of China (Grant Nos. 11521303, 11733010, 11873103, and 12373071). T.C. was supported by the Science and Technology Development Fund, Macau SAR (No. 0147/2023/RIA3)\rev{, and the Guangdong Basic and Applied Basic Research Foundation (No. 2024A1515012239)}.
\end{acknowledgments}


\appendix
\section{Derivation of the Linearized Equations for Magnetohydrodynamic Waves}\label{equation}

We derive the perturbation equations used in Section~\ref{sec2}. The perturbation variables are the density perturbation $\rho'$, the magnetic-field perturbation $\boldsymbol{B}=(B_x,B_y,B_z)$, the velocity perturbation $\boldsymbol{v}=(v_x,v_y,v_z)$, and the pressure perturbation $p'$. The unperturbed velocity is assumed to be zero, and the background magnetic field is taken to be uniform and vertical, \[ \boldsymbol{B}_0=B_0\boldsymbol{e}_z\,. \] The background density is written as \[ \rho(z)=\rho_0+\tilde{\rho}(z)\,, \] where $\rho_0$ is a constant reference density and $|\tilde{\rho}|\ll\rho_{0}$. Here, $\tilde{\rho}$ denotes the weak background stratification and should not be confused with the density perturbation $\rho'$. The background pressure $p_0$ depends only on $z$. Under these assumptions, the momentum equation (\ref{consecutive_of_momentum}) and the induction equation (\ref{magnet}) can be written in component form as \begin{equation}\label{first_step} 
\begin{aligned} 
\frac{\partial v_x}{\partial t} &= -\frac{1}{\rho_0}\partial_x p' +\frac{1}{4\pi\rho_0} \left( \partial_z B_x-\partial_x B_z \right)B_0\,, \\ 
\frac{\partial v_y}{\partial t} &= -\frac{1}{\rho_0}\partial_y p' +\frac{1}{4\pi\rho_0} \left( \partial_z B_y-\partial_y B_z \right)B_0\,, \\ \frac{\partial v_z}{\partial t} &= \frac{\rho'}{\rho_0^2} \partial_z p_0 -\frac{1}{\rho_0}\partial_z p'\,, \\
\frac{\partial B_x}{\partial t} &= B_0\partial_z v_x\,, \\
\frac{\partial B_y}{\partial t} &= B_0\partial_z v_y\,, \\ \frac{\partial B_z}{\partial t} &= -B_0\partial_x v_x -B_0\partial_y v_y\,. 
\end{aligned} 
\end{equation} 
All perturbations are assumed to have the normal-mode form $ e^{i(\omega t-k_xx-k_yy)}$,  and the same symbols are used for the corresponding $z$-dependent amplitudes. The incompressibility condition and the density perturbation equation then become \begin{equation}\label{conservation_mass_energy} 
\begin{aligned} 
\frac{\mathrm d v_z}{\mathrm d z} &= ik_x v_x+ik_y v_y\,, \\ 
i\omega \rho' &= -\frac{\mathrm d \tilde{\rho}}{\mathrm d z}v_z\,. 
\end{aligned} 
\end{equation} 
Under the same Fourier convention, equation~(\ref{first_step}) becomes \begin{equation}\label{magnetic} 
\begin{aligned} 
\frac{\mathrm d v_x}{\mathrm d z} &= \frac{i\omega}{B_0}B_x\,, \\ 
\frac{\mathrm d v_y}{\mathrm d z} &= \frac{i\omega}{B_0}B_y\,, \\
B_z &= \frac{B_0}{\omega} \left( k_xv_x+k_yv_y \right)\,, \\ 
iv_x &= \frac{ik_x p'}{\rho_0\omega} + \frac{B_0}{4\pi\rho_0\omega} \left( \frac{\mathrm d B_x}{\mathrm d z} +ik_xB_z \right)\,, \\
iv_y &= \frac{ik_y p'}{\rho_0\omega} + \frac{B_0}{4\pi\rho_0\omega} \left( \frac{\mathrm d B_y}{\mathrm d z} +ik_yB_z \right)\,. \end{aligned} \end{equation} Eliminating $B_x$, $B_y$, and $B_z$ from (\ref{magnetic}), and introducing \[ h'=\frac{p'}{\rho_0}\,, \qquad v_A^2=\frac{B_0^2}{4\pi\rho_0}\,, \] we obtain  \begin{equation}\label{v} \begin{aligned} \frac{\mathrm d^2 v_x}{\mathrm d z^2} &= k_x\left(k_xv_x+k_yv_y\right) +\frac{k_x\omega}{v_A^2}h' -\frac{\omega^2}{v_A^2}v_x\,, \\
\frac{\mathrm d^2 v_y}{\mathrm d z^2} &= k_y\left(k_xv_x+k_yv_y\right) +\frac{k_y\omega}{v_A^2}h' -\frac{\omega^2}{v_A^2}v_y\,. 
\end{aligned} 
\end{equation} 
Defining $ \Delta=k_xv_x+k_yv_y$, $\zeta=k_xv_y-k_yv_x$, and $k_\perp^2=k_x^2+k_y^2$, equation (\ref{S}) is obtained by multiplying the first equation of (\ref{v}) by $k_x$ and the second by $k_y$, and then adding the two resulting equations. Similarly, equation~(\ref{T}) is obtained by multiplying the second equation of (\ref{v}) by $k_x$ and the first by $k_y$, and then subtracting the latter from the former. Using the hydrostatic balance relation $\frac{\mathrm d p_0}{\mathrm d z} = -\rho_0 g$, the vertical momentum equation can be written as \begin{equation}\label{consecutive} 
i\omega v_z = \frac{\rho'}{\rho_0^2} \frac{\mathrm d p_0}{\mathrm d z} -\frac{\mathrm d}{\mathrm d z} \left( \frac{p'}{\rho_0} \right)\,. 
\end{equation} 
Following \citet{Astrophysical_flow}, equation~(\ref{consecutive}) together with the density relation in (\ref{conservation_mass_energy}) gives \begin{equation}\label{step_next_consecutive} 
\begin{aligned} 
\frac{\mathrm d h'}{\mathrm d z} &= -i v_z \left( \omega+\frac{\Gamma_\rho g}{\omega} \right)\,, \\ \frac{\rho'}{\rho_0} &= i\frac{\Gamma_\rho}{\omega}v_z\,, 
\end{aligned} 
\end{equation} 
where $\Gamma_\rho=(1/\rho_0)\mathrm{d}\tilde{\rho}/\mathrm{d}z$, so that $N^2=-g\Gamma_\rho$. Introducing the vertical displacement $\xi_z$ through $v_z=i\omega\xi_z$, the first equation of (\ref{conservation_mass_energy}) yields equation~(\ref{xi}). Substituting this relation together with $N^2=-g\Gamma_\rho$ into the first equation of (\ref{step_next_consecutive}) yields equation~(\ref{h'}).

\section{Derivation of the Wave-Energy Conservation Law and Energy Flux}
\label{app:energy_flux}

This appendix derives the wave-energy conservation law and the associated energy flux used in Section~\ref{sec2} from the linear magneto-Boussinesq equations~(\ref{longitudinal})--(\ref{magnet}). The notation follows that of the main text. The conservation law is first derived for real perturbation fields. Complex amplitudes with a real angular frequency $\omega$ and time dependence $e^{i\omega t}$ are introduced only when evaluating the period-averaged energy flux. Taking the scalar product of the momentum equation~(\ref{consecutive_of_momentum}) with $\boldsymbol v$ gives 
\begin{equation} 
\rho_0\boldsymbol v\cdot\frac{\partial\boldsymbol v}{\partial t} = -\boldsymbol v\cdot\nabla p' -\rho' g v_z +\frac{1}{4\pi}\boldsymbol v\cdot \left[ \left(\nabla\times\boldsymbol B\right)\times\boldsymbol B_0 \right]\,. 
\end{equation} 
The incompressibility condition $\nabla\cdot\boldsymbol v=0$ converts the pressure work into a divergence, 
\begin{equation}
-\boldsymbol v\cdot\nabla p' = -\nabla\cdot(p'\boldsymbol v)\,. 
\end{equation}
The kinetic-energy balance therefore becomes 
\begin{equation}
\frac{\partial}{\partial t}\left(\frac{1}{2}\rho_0v^2\right) +\nabla\cdot(p'\boldsymbol v) = -\rho'gv_z +\frac{1}{4\pi}\boldsymbol v\cdot \left[ \left(\nabla\times\boldsymbol B\right)\times\boldsymbol B_0 \right]\,. \label{bouss_kinetic_energy} 
\end{equation} 
The buoyancy work may be written as the time derivative of a local potential-energy density. Multiplying the density equation~(\ref{consecutive_of_energy}) by $g^2\rho'/(\rho_0N^2)$, and noting that $N^2$ is a prescribed background quantity independent of time, yields 
\begin{equation} 
\frac{\partial}{\partial t} \left( \frac{g^2\rho'^2}{2\rho_0N^2} \right) = \rho'gv_z\,. \label{bouss_buoyancy_energy} 
\end{equation} The magnetic contribution follows from the induction equation~(\ref{magnet}). Taking the scalar product of the induction equation with $\boldsymbol B/(4\pi)$ gives 
\begin{equation} 
\frac{\partial}{\partial t} \left( \frac{B^2}{8\pi} \right) = \frac{1}{4\pi} \boldsymbol B\cdot \nabla\times (\boldsymbol v\times\boldsymbol B_0)\,. 
\end{equation} 
The vector identity 
\begin{equation}
\nabla\cdot \left[ \boldsymbol B\times \left( \boldsymbol v\times\boldsymbol B_0 \right) \right] = -\boldsymbol v\cdot \left[ \left( \nabla\times\boldsymbol B \right) \times\boldsymbol B_0 \right] -\boldsymbol B\cdot \nabla\times \left( \boldsymbol v\times\boldsymbol B_0 \right) 
\end{equation}
then gives 
\begin{equation} 
\frac{\partial}{\partial t} \left( \frac{B^2}{8\pi} \right) +\nabla\cdot \left[ \frac{1}{4\pi} \boldsymbol B\times \left( \boldsymbol v\times\boldsymbol B_0 \right) \right] = -\frac{1}{4\pi} \boldsymbol v\cdot \left[ \left( \nabla\times\boldsymbol B \right) \times\boldsymbol B_0 \right]\,. \label{bouss_magnetic_energy} 
\end{equation} 
Equations~(\ref{bouss_kinetic_energy}), (\ref{bouss_buoyancy_energy}), and~(\ref{bouss_magnetic_energy}) combine to eliminate the buoyancy-work and Lorentz-force work terms. The resulting quadratic wave-energy conservation law associated with the linear magneto-Boussinesq equations is 
\begin{equation} 
\frac{\partial E_{\rm wave}}{\partial t} + \nabla\cdot\boldsymbol S_{\rm flux} = 0\,, 
\end{equation} with 
\begin{equation} 
E_{\rm wave} = \frac{1}{2}\rho_0v^2 + \frac{g^2\rho'^2}{2\rho_0N^2} + \frac{B^2}{8\pi}\,, 
\end{equation} 
and 
\begin{equation} 
\boldsymbol S_{\rm flux} = p'\boldsymbol v + \frac{1}{4\pi} \boldsymbol B\times \left( \boldsymbol v\times\boldsymbol B_0 \right)\,. \label{appendix_wave_flux} \end{equation} 
Here $v^2\equiv\boldsymbol v\cdot\boldsymbol v$ and $B^2\equiv\boldsymbol B\cdot\boldsymbol B$ for the real perturbation fields. Since the present analysis is restricted to stably stratified regions with $N^2>0$, all three contributions to $E_{\rm wave}$ are positive definite, and hence $E_{\rm wave}$ is a positive quadratic energy density. This conservation law applies in the source-free, nondissipative regions governed by equations~(\ref{longitudinal})--(\ref{magnet}). It remains to evaluate the vertical component of this flux for the MGW--SM subsystem considered in the main text. For physical fields represented by complex amplitudes $A$ and $C$ with time dependence $e^{i\omega t}$, 
\begin{equation}
\overline{ \operatorname{Re}(Ae^{i\omega t}) \operatorname{Re}(Ce^{i\omega t}) } = \frac{1}{2} \operatorname{Re} \left( A^*C \right)\,. 
\end{equation} 
The pressure contribution is $S_{{\rm p},z} = p'v_z$. 
The averaging rule gives 
\begin{equation} 
\overline{S_{{\rm p},z}} = \frac{1}{2} \operatorname{Re} \left( p'^*v_z \right)\,. 
\end{equation} 
Together with $p'=\rho_0h'$ and $v_z=i\omega\xi_z$, this gives \begin{equation} 
\frac{\overline{S_{{\rm p},z}}}{\rho_0} = \frac{1}{2} \operatorname{Re} \left( i\omega h'^*\xi_z \right)\,. \label{pressure_flux_z} 
\end{equation} 
The magnetic part is \begin{equation} 
\boldsymbol S_{\rm mag} = \frac{1}{4\pi} \boldsymbol B\times \left( \boldsymbol v\times\boldsymbol B_0 \right)\,. 
\end{equation}
For the vertical background field $\boldsymbol B_0=B_0\boldsymbol e_z$, its vertical component reduces to 
\begin{equation} \left[ \boldsymbol B\times \left( \boldsymbol v\times\boldsymbol B_0 \right) \right]_z = -B_0(B_xv_x+B_yv_y)\,.
\end{equation}
For $k_y=0$, the variables separate into the MGW--SM subsystem and the decoupled Alfv\'en branch. The latter is represented by $\zeta=k_xv_y-k_yv_x$. Since the present flux calculation is restricted to the MGW--SM subsystem, we set the Alfv\'en-branch amplitude to zero. For the present case $k_y=0$, this reduces to $\zeta=k_xv_y$, and therefore $v_y=0$ for $k_x\neq0$. The $y$-component of the induction equation then gives $i\omega B_y=B_0\,dv_y/dz=0$, so $B_y=0$ for $\omega\neq0$. The vertical magnetic flux therefore reduces to 
\begin{equation} S_{{\rm mag},z} = -\frac{B_0}{4\pi} B_xv_x\,. 
\end{equation} 
For the same complex-amplitude convention, 
\begin{equation} 
\overline{S_{{\rm mag},z}} = -\frac{B_0}{8\pi} \operatorname{Re} \left( B_x^*v_x \right)\,. 
\end{equation}
The $x$-component of the induction equation gives $i\omega B_x = B_0\frac{dv_x}{dz}$.  Since $\Delta=k_xv_x$ and $\delta=d\Delta/dz$ for $k_y=0$, 
\begin{equation} 
v_x = \frac{\Delta}{k_x}\,, \qquad \frac{dv_x}{dz} = \frac{\delta}{k_x}\,, \qquad B_x = \frac{B_0}{i\omega} \frac{\delta}{k_x}\,. 
\end{equation} 
The time-averaged magnetic flux then becomes 
\begin{equation} \frac{\overline{S_{{\rm mag},z}}}{\rho_0} = \frac{1}{2} \operatorname{Re} \left[ i\omega \left( \frac{v_A^2}{k_x^2\omega^2} \Delta^*\delta \right) \right]\,, \label{magnetic_flux_z} 
\end{equation} 
where $v_A^2=B_0^2/(4\pi\rho_0)$. Combining equations~(\ref{pressure_flux_z}) and~(\ref{magnetic_flux_z}), the vertical component of the time-averaged wave-energy flux becomes \begin{equation} 
\overline{ \left( \frac{\boldsymbol S_{\rm flux}}{\rho_0} \right)_z} = \frac{1}{2} \operatorname{Re} \left[ i\omega \left( h'^*\xi_z + \frac{v_A^2}{k_x^2\omega^2} \Delta^*\delta \right) \right]\,, 
\end{equation} 
which is equation~(\ref{energy}).

\clearpage
\bibliography{references}{}
\bibliographystyle{aasjournalv7}



\end{document}